%% file: main.tex
\documentclass[letterpaper,twocolumn,10pt]{article}
\usepackage{usenix2019_v3}

\usepackage{amsmath,amssymb}
\usepackage{algorithm}
\usepackage{algpseudocode}
\usepackage{booktabs}
\usepackage{siunitx}
\usepackage{caption}
\usepackage{graphicx}
\usepackage{enumitem}
\usepackage{etoolbox}

\setlist[itemize]{topsep=2pt,itemsep=1pt,parsep=0pt,partopsep=0pt}
\makeatletter
\patchcmd{\@maketitle}{\vbox to 1.9in}{\vbox}{}%
  {\PackageError{manuscript}{Could not adjust title block height}{}}
\renewcommand\section{\@startsection{section}{1}{\z@}%
  {-1.8ex}{0.6ex}%
  {\normalfont\large\bfseries}}
\renewcommand\subsection{\@startsection{subsection}{2}{\z@}%
  {-1.3ex}{0.5ex}%
  {\normalfont\large\bfseries}}
\renewcommand\subsubsection{\@startsection{subsubsection}{3}{\z@}%
  {-1.3ex}{0.5ex}%
  {\normalfont\normalsize\bfseries}}
\renewcommand\paragraph{\@startsection{paragraph}{4}{\z@}%
  {0.7ex}{-1em}%
  {\normalfont\normalsize\bfseries}}
\makeatother

\graphicspath{
  {chapter/00_abstract/figures/}
  {chapter/01_introduction/figures/}
  {chapter/02_background/figures/}
  {chapter/03_method/figures/}
  {chapter/04_experiments/figures/}
  {chapter/appendix/figures/}
}

\title{\Large\bf Beyond Stage Isolation: Cross-Stage Encoder
Reuse and I/O--Compute Orchestration for Open-Loop VLA RL Post-Training}
\author{%
\normalfont Ming Li, Ziqi Shi, Jiaxin Lai, Juntao Huang, Qiang Wang, Shaohuai Shi\thanks{Corresponding author.}\\
\normalfont Harbin Institute of Technology, Shenzhen\\
\normalfont\small\texttt{lim@stu.hit.edu.cn}, \texttt{26b951142@stu.hit.edu.cn}\\
\normalfont\small\texttt{24s051024@stu.hit.edu.cn}, \texttt{24s151024@stu.hit.edu.cn}\\
\normalfont\small\texttt{qiang.wang@hit.edu.cn}, \texttt{shaohuais@hit.edu.cn}%
}
\date{}

\begin{document}

\maketitle

\input{chapter/00_abstract/abstract.tex}

\section{Introduction}
\input{chapter/01_introduction/introduction.tex}

\section{Background and Motivation}
\input{chapter/02_background/background.tex}

\input{chapter/03_method/method.tex}

\begingroup
\setlength{\parskip}{0pt}
\setlength{\textfloatsep}{6pt}
\section{Evaluation}
\label{sec:evaluation}
\input{chapter/04_experiments/experiments.tex}

\par
\endgroup

\section{Related Work}
\input{chapter/05_related_work/related_work.tex}

\section{Conclusion}
\input{chapter/06_conclusion/conclusion.tex}

\paragraph{AI Assistance.}
We used coding agents to assist with system implementation 
and debugging, and AI tools to improve the clarity, organization, 
and wording of the manuscript.

\bibliographystyle{plain}
\bibliography{reference/references}

\clearpage
\appendix
\input{chapter/appendix/appendix.tex}

\end{document}

%% file: chapter/00_abstract/abstract.tex
\begin{abstract}
Reinforcement learning (RL)-based post-training has become an important
approach for improving multimodal models but incurs substantial overhead due to
its iterative, multi-stage workflow. Existing systems primarily organize model
execution around algorithmic stages. This stage-bounded execution model limits
both computation reuse and I/O--compute overlap. In vision-intensive open-loop
vision-language-action (VLA) post-training, different stages repeatedly encode
the same visual inputs, resulting in substantial computational redundancy.
Meanwhile, I/O operations---including input preparation, inter-stage data
transfer, and output post-processing---incur substantial overhead. Stage-local
pipelining overlaps these operations with computation within each RL stage,
but cannot fully hide their latency.

We present a system for efficient VLA RL post-training that organizes model
computation and I/O across stage boundaries according to reuse relationships
and task dependencies. Our design introduces two complementary mechanisms.
First, version-aware encoder reuse shares visual representations across stages
while preserving parameter-version consistency and gradient propagation.
Second, a graph-based I/O--compute orchestrator integrates an offline planner
and an event-driven runtime. Its planner uses profiled costs to choose task
granularity and execution order, while its runtime uses the resulting plan to
overlap I/O and model computation across stages.

Across dense and MoE models, visual input lengths, and cluster sizes, our
system achieves end-to-end speedups of up to $2.80\times$ over VERL with
TransferQueue and $2.17\times$ over RLinf.
\end{abstract}

%% file: chapter/01_introduction/introduction.tex
Reinforcement learning (RL) has become an important approach to post-training
language models~\cite{openai_o1,deepseek_r1}, multimodal large language models
(MLLMs)~\cite{videor1,longvila-r1}, and vision-language-action (VLA)
models~\cite{Alpamayo-R1,autovla}. Each RL iteration
typically involves multiple stages, including rollout, old-log-probability
computation, and actor updates, as well as optional reward
evaluation and reference-model inference~\cite{sheng2024hybridflow}. Executing
these stages requires both model computation and associated data preparation,
transfer, and output processing. End-to-end iteration time therefore depends
not only on the efficiency of individual stages but also on how these
activities are coordinated across the workflow.

Existing systems improve different aspects of post-training execution. RL
systems provide workflow scheduling, resource allocation, communication, and
pipelining across RL stages~\cite{mei2024realhf,zhong2024rlhfuse,stream_rl,
gao2025rollpacker,lei2024puzzle,yu2025rlinf}. MLLM training systems exploit
the different execution characteristics of vision encoders and language
backbones through component-specific parallelism and pipeline
scheduling~\cite{feng2024optimus,huang2024distmm,zhang2024disttrain}. Data
systems reduce the cost of loading, preparing, and transferring
data~\cite{datahelix,distflow,wang2026flexrl,transfer_queue}. Despite 
these advances, organizing execution around algorithmic stages can lead 
to redundant execution of shareable model computations and GPU 
underutilization caused by waiting for unrelated upstream post-processing 
and delayed input preparation.

\begin{figure}[t]
    \centering
    \includegraphics[
        width=\columnwidth,
        trim={270bp 250bp 0bp 380bp},
        clip
    ]{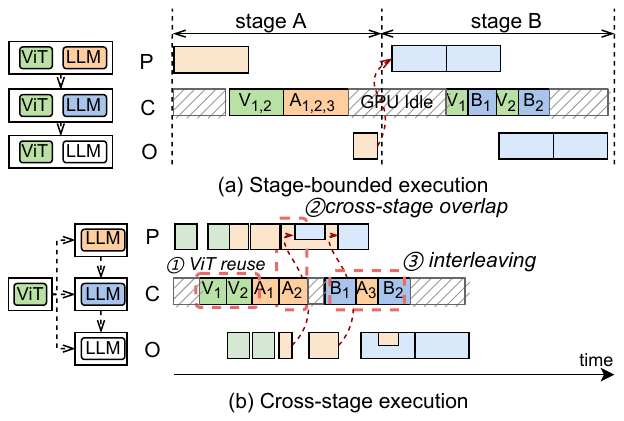}
    \caption{
        Stage-bounded versus cross-stage execution: ViT reuse, I/O--compute
        overlap, and computation interleaving. P/C/O denote
        prepare/compute/post-process; subscripts identify chunks within each
        operation, and dashed arrows indicate chunk-level data dependencies.
    }
    \label{fig:intro_overview}
\end{figure}

These limitations become particularly costly in vision-intensive VLA
post-training, where each input contains images from multiple camera views and
historical time steps~\cite{Alpamayo-R1,autovla}. First, as illustrated in
Figure~\ref{fig:intro_overview}(a), different RL stages independently execute
vision transformer (ViT) computations on the same visual inputs. Group-based
algorithms such as GRPO further amplify this redundancy when multiple responses
from the same prompt are processed independently~\cite{Deepseekmath}. Such
repetition is expensive because visual encoding accounts for a substantial
fraction of model computation: at 9K visual tokens, our timing-difference
estimates attribute 43.1\% of actor forward/backward time to ViT-related
computation in Qwen3.5-2B and 23.0\% in
Qwen3-VL-4B~(\S~\ref{sec:motivation}).

Second, I/O operations---input preparation, intermediate-data transfer, and
output post-processing around model execution---become expensive with large
visual inputs. Stage-bounded execution exposes this overhead as GPU idle time
between computations (Figure~\ref{fig:intro_overview}(a)). In our profiling,
these activities contribute to non-compute time accounting for 13\%--35\% of
iteration time, despite existing data
optimizations~\cite{datahelix,distflow,wang2026flexrl,transfer_queue}.
Stage-local I/O–compute pipelining can hide some of this overhead by overlapping
 I/O and computation across micro-batches within each stage, but is constrained
  by the amount of computation available for overlap and the number of micro-batches.

These costs motivate eliminating redundant visual computation and reducing
exposed I/O across stage boundaries. A key observation is that algorithmic stage 
boundaries do not necessarily reflect computation reuse relationships or actual 
execution dependencies. For example, ViT computations using identical visual inputs 
and encoder parameter versions can serve multiple RL stages, allowing their results 
to be shared rather than independently recomputed. Meanwhile, downstream preparation 
may depend on only a subset of upstream outputs, and control operations may 
require predecessor computation to finish but not its associated I/O. These 
dependencies do not impose full-stage barriers, creating opportunities to reduce 
I/O stalls by overlapping I/O and computation across stages.

To exploit these opportunities, we propose a \textbf{cross-stage execution view} 
that organizes
model operations and I/O tasks according to their reuse relationships and
actual dependencies (Figure~\ref{fig:intro_overview}(b)). Coordinating these
opportunities is particularly important because encoder reuse reduces the
computation available to hide I/O while introducing explicit feature and
gradient exchange. Building on this view, we develop a unified execution
framework with two complementary mechanisms.

The first mechanism is \textbf{version-aware cross-stage encoder reuse}. To
share visual computation beyond stage boundaries, we decouple vision-encoder
execution from stage-specific model invocations through a shared encoder
manager (Figure~\ref{fig:intro_overview}(1)). The manager shares an encoder 
result only among operations using identical visual inputs and encoder parameter 
versions. For encoder training, it routes feature gradients from downstream backward 
passes to the corresponding encoder execution and aggregates them before encoder 
backward, preserving the gradient contributions of all operations sharing that result. 
Since decoupled execution also requires visual features and
encoder forward states to remain available across operations, we use
reference-based data management to avoid redundant data materialization and
optional forward-state recomputation to reduce activation memory overhead.

The second mechanism is \textbf{graph-based I/O--compute orchestration}.
An asynchronous I/O proxy decouples input preparation and output
post-processing from model computation, allowing these activities to be
scheduled independently. As illustrated in Figure~\ref{fig:intro_overview}(b),
I/O from one stage can overlap with computation from another, while
computations from different stages can be interleaved to fill GPU idle
periods caused by I/O stalls. However, the effectiveness of such execution
depends jointly on task granularity and execution order. Task granularity
determines task costs and dependencies, while execution order determines when
intermediate results become available and which computations can overlap with
I/O. We capture these relationships in cost-annotated task graphs and use an
offline planner to jointly select task granularity and execution order under
dependency, resource, and memory constraints. An event-driven runtime executes
the plan at the selected task granularity, using the planned compute order as
priorities while adapting to actual task completion.

Across dense and MoE models, visual input lengths, and cluster sizes, our
system achieves end-to-end speedups of up to $2.80\times$ over VERL+TQ and
$2.17\times$ over RLinf. Ablation and profiling results demonstrate the
complementary benefits of encoder reuse and cross-stage I/O--compute overlap,
while revealing how feature exchange and memory overheads affect the realized
gains.

%% file: chapter/02_background/background.tex
\input{chapter/02_background/01_vla_workloads.tex}
\input{chapter/02_background/02_rl_post_training.tex}
\input{chapter/02_background/03_motivating_characterization.tex}

%% file: chapter/02_background/01_vla_workloads.tex
\subsection{Vision-Language-Action Workloads}
\label{sec:vla-background}

\paragraph{Model architecture.}
Vision-language-action (VLA) models extend vision-language models from
multimodal understanding to action or trajectory prediction
\cite{openvla2024,pi0,Alpamayo-R1}. They combine a vision encoder with a
language or policy backbone, sometimes with a separate action expert
\cite{pi0,Alpamayo-R1}. We focus on the encoder, which transforms visual
inputs into features, and the backbone, which consumes them to predict actions.

\input{chapter/02_background/figures/workload_characterization_float.tex}

\paragraph{Workload characteristics.}
We study open-loop VLA post-training rather than interactive VLA
RL~\cite{vlarl,simplevlarl,rlinfvla}. In our autonomous-driving workloads,
each sample contains prerecorded images from multiple camera views and
historical time steps, together with short instructions. The model uses these
inputs to predict a trajectory, which is then scored by a reward
function~\cite{Alpamayo-R1,autovla}. As
Figure~\ref{fig:workload-characterization}(a) shows, these workloads combine
large visual inputs with short trajectory outputs, whereas reasoning
workloads can generate long responses. Video reasoning can exhibit similar
input-intensive characteristics~\cite{zhou2025rlwild,videor1,longvila-r1}.
We characterize the execution costs of these workloads in
\S~\ref{sec:motivation}.

%% file: chapter/02_background/figures/workload_characterization_float.tex
\begin{figure*}[t]
\centering
\begin{minipage}[b]{0.305\textwidth}
\centering
\begin{minipage}[c][1.65in][c]{\linewidth}
\centering
\footnotesize
\renewcommand{\arraystretch}{1.1}
\setlength{\tabcolsep}{3pt}
\begin{tabular}{lrr}
\toprule
Workload & Input & Output \\
\midrule
Math reasoning & 126.5 & 9,839.3 \\
Image understanding & $\lesssim$4K & 5,911.6 \\
Video understanding & 3,123.1 & 166.5 \\
Driving VLA (ours) & 3K--15K & $\leq$128 \\
\bottomrule
\end{tabular}
\end{minipage}
\par\smallskip
\footnotesize\textbf{(a) Input/output tokens}
\end{minipage}\hfill
\begin{minipage}[b]{0.37\textwidth}
\centering
\includegraphics[width=\linewidth]{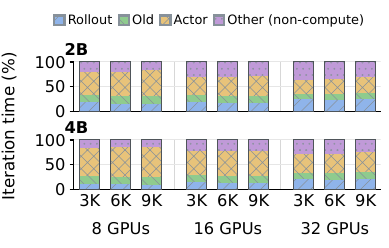}
\par\smallskip
\footnotesize\textbf{(b) Iteration-time breakdown}
\end{minipage}\hfill
\begin{minipage}[b]{0.305\textwidth}
\centering
\includegraphics[width=\linewidth]{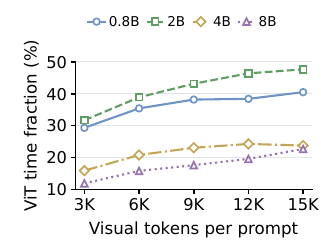}
\par\smallskip
\footnotesize\textbf{(c) ViT fraction of actor time}
\end{minipage}
\caption{Workload characterization. (a) Input/output token lengths of representative RL workloads~\cite{zhou2025rlwild}; VLA uses 3K--15K visual plus 100--200 instruction tokens and $\leq$128 output tokens.
(b) Iteration-time fractions (2B top, 4B bottom); Old: old-log-probability computation; Non-compute: remaining iteration time. No reference policy; negligible reward time omitted.
(c) Estimated ViT fraction of actor forward/backward time (16 GPUs).}
\label{fig:workload-characterization}
\end{figure*}

%% file: chapter/02_background/02_rl_post_training.tex
\subsection{RL-Based Post-Training}
\label{sec:rl-background}

\paragraph{RL workflow.}
An RL post-training iteration commonly includes rollout, reward evaluation,
old-log-probability computation, and actor update, with reference-policy
inference when required
\cite{sheng2024hybridflow,yu2025rlinf}. We focus on a GRPO-style workflow
\cite{Deepseekmath,Alpamayo-R1,alphadrive}: it generates multiple
responses per prompt for policy updates. Model operations across stages
consume the same visual observations; responses from one prompt also share
these inputs.

\paragraph{System execution and dataflow.}
Existing systems organize execution around algorithmic stages, which may share
GPUs (colocated), use separate resource pools (disaggregated), or combine both
placements~\cite{sheng2024hybridflow,yu2025rlinf}. Each stage prepares and
dispatches inputs, runs model computation, and post-processes outputs for
successor stages. The exchanged data include visual inputs, responses, log
probabilities, rewards, and advantages.

Large multimodal inputs make efficient data exchange important. Centralized
routing can add serialization and transfer overhead
\cite{zhou2025rlwild,sheng2024hybridflow}.
TransferQueue uses reference passing~\cite{transfer_queue}, FlexRL distributes
data loading and preprocessing~\cite{wang2026flexrl}, and RLinf supports
asynchronous inter-worker communication~\cite{yu2025rlinf}. These mechanisms
reduce data-handling costs but do not necessarily hide the remaining latency
on the workflow critical path: overlap depends on how data handling is
coordinated with model computation.

%% file: chapter/02_background/03_motivating_characterization.tex
\subsection{Workload Characterization}
\label{sec:motivation}

We profile stage-level iteration time on VERL with TransferQueue~\cite{transfer_queue},
using Qwen3.5-2B and Qwen3-VL-4B at target visual-token counts of 3K, 6K, and 9K
across 1-, 2-, and 4-node configurations. Other workload and hardware details follow
the experimental setup in \S~\ref{sec:eval-setup}.

Unlike reasoning-oriented LLM workloads where rollout often dominates an RL
iteration~\cite{hu2024openrlhf,gao2025rollpacker}, execution time in open-loop VLA
workloads is distributed across multiple stages, partly due to their relatively short
responses. As shown in Figure~\ref{fig:workload-characterization}(b), actor update accounts for
28\%--61\% of iteration time across the plotted configurations, while rollout and
old-log-probability computation account for approximately 11\%--26\% and
11\%--16\%, respectively. Non-compute is the iteration time outside these three computation stages,
accounting for 13\%--35\%. Both multi-stage computation and non-compute
overhead therefore matter for end-to-end efficiency.

\subsubsection{Redundant Vision Encoding Across Stages}

Vision encoding constitutes a substantial fraction of actor computation in these
workloads. Figure~\ref{fig:workload-characterization}(c) reports the estimated ViT fraction of actor
forward/backward time across model scales and visual-token targets. We calculate it
as the reduction in actor time after separating ViT execution, normalized by baseline
actor time. From 3K to 15K visual tokens, the estimated ViT fraction rises from
31.7\% to 47.7\% for 2B and from 15.9\% to 23.7\% for 4B, reaching 43.1\%
and 23.0\% at 9K, respectively.

More importantly, this encoding cost can be incurred repeatedly throughout an RL
iteration. Under stage-oriented execution, rollout, old-log-probability
computation, and actor update process the same visual observations but encode them
independently. Group-based RL can further amplify this repetition when multiple
responses derived from the same visual prompt are processed independently. Such
repeated encoding is redundant across stages when the visual inputs and encoder
parameter versions are identical.

Existing multimodal training systems explore encoder--backbone disaggregation
to accommodate different computational characteristics through independent
execution and resource configuration
\cite{zhang2024disttrain,huang2024distmm,feng2024optimus}. However, component
disaggregation does not itself eliminate redundant encoder computation across
RL stages. Group-based RL optimizations exploit shared-prefix computation
among responses derived from the same
prompt~\cite{prefixgrouper2025,prefixflow2026}. Extending such reuse across RL
stages additionally requires coordinating feature exchange and encoder
parameter versions across different stage execution strategies, which
shared-prefix reuse alone does not address. A trainable encoder also requires
correctly aggregating gradients from downstream training operations that share
its results.

\subsubsection{Limited I/O--Compute Overlap}

Figure~\ref{fig:workload-characterization}(b) shows that non-compute work still accounts
for 13\%--35\% of iteration time under TransferQueue-based
data exchange and cached video frames. Data preparation, transfer, and
post-processing contribute to this overhead and motivate I/O--compute overlap.
Disaggregating multimodal models may further add
add I/O overhead: separating vision encoders from language backbones requires
transferring visual features between components~\cite{zhang2024disttrain,
huang2024distmm,feng2024optimus}. More generally, data-pipeline studies show
that input preparation and loading can remain on the critical path even when
overlapped with GPU computation~\cite{feeding_the_beast,mohan2021datastalls}.
Thus, accelerating model computation alone may leave substantial I/O overhead.

\begin{figure}[t]
    \centering
    \includegraphics[width=\columnwidth]{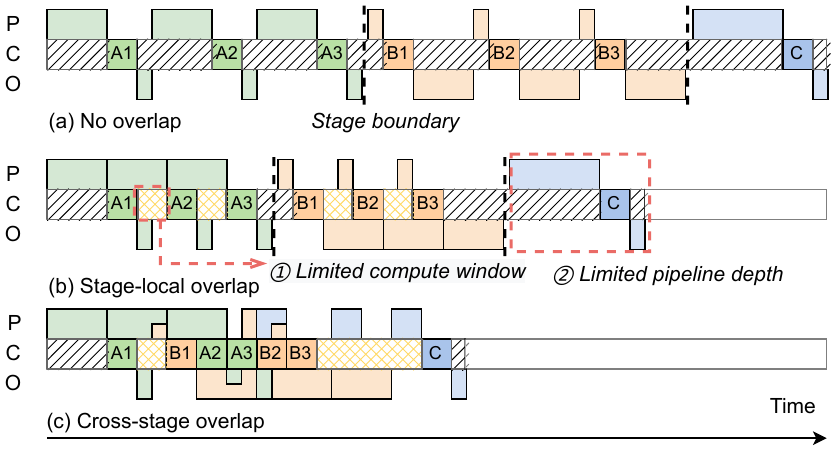}
    \caption{I/O--compute overlap under different execution strategies.
    Diagonal hatching marks GPU idle time during non-overlapped I/O;
    cross-hatching marks residual I/O stalls when computation is insufficient
    to hide I/O.}
    \label{fig:io-compute-overlap}
\end{figure}

A natural approach to hiding I/O latency is stage-local I/O--compute pipelining, which
overlaps I/O with model computation across micro-batches within individual
stages. However, its effectiveness is constrained by two factors, as illustrated in
Figure~\ref{fig:io-compute-overlap}(b).

\noindent\textbf{Limited computation window.} Even with sufficient pipeline depth, I/O
latency may exceed the computation available for overlap, leaving residual I/O stalls
(\textcircled{1} in Figure~\ref{fig:io-compute-overlap}(b)). This limitation is
particularly relevant when visual data preparation or intermediate-data transfers are
expensive relative to model computation.

\noindent\textbf{Limited pipeline depth.} Large micro-batches can improve computational
efficiency but reduce the number of micro-batches available for pipelining. For
example, with a global batch size of 512 and a local micro-batch size of 16,
eight-way data parallelism yields only four micro-batches per replica, decreasing to
two under sixteen-way data parallelism. With fewer micro-batches, pipeline startup and
drain overheads become more difficult to amortize. In the extreme case of a single
micro-batch, no intra-stage pipelining across micro-batches is possible
(\textcircled{2} in Figure~\ref{fig:io-compute-overlap}(b)).

Stage-local pipelining uses only computation within its stage. However, actual dependencies
can permit preparation for a later stage to overlap with current computation, or
post-processing to overlap with successor computation. Runtime controls such as
rollout sleep and weight synchronization constrain dependent model operations but
need not block independent I/O. Figure~\ref{fig:io-compute-overlap}(c) illustrates
how workflow-level coordination can use these opportunities and interleave ready
compute tasks across stages.

\subsubsection{Design Implications: Beyond Stage Boundaries}

The above observations reveal a mismatch between algorithmic stage boundaries and
system optimization opportunities. Algorithmic stages define the logical post-training
workflow but should not impose execution constraints beyond the actual dependencies
among operations. We therefore advocate shifting the execution abstraction from
algorithmic stages to individual operations.

\begin{figure}[h]
    \centering
    \includegraphics[width=\columnwidth]{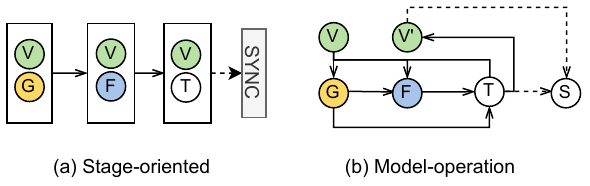}
    \caption{From stage-oriented to model-operation execution. V and V$'$ denote
    ViT forward and backward; G, F, and T denote LLM generation, forward, and
    forward/backward, respectively; S denotes weight synchronization.}
    \label{fig:stage-operation-flow}
\end{figure}

As illustrated in Figure~\ref{fig:stage-operation-flow}, decomposing multimodal
model invocations into ViT forward, LLM generation, LLM forward/backward, and ViT
backward exposes operations and their dependencies across algorithmic stages.
Operations can share a ViT result when they use the same visual input and compatible
encoder parameter versions. However, decomposing model operations alone does not
show when data preparation and post-processing can proceed independently of model
computation. We therefore further expand this operation-level representation into separate
tasks for I/O, model computation, and control operations such as weight
synchronization, connected by their actual data and control dependencies
(\S~\ref{sec:execution_graph}).
This lets the scheduler overlap I/O with computation across stages and interleave
ready compute operations (Figure~\ref{fig:intro_overview}). These optimizations
complement each other: ViT reuse removes redundant encoding, while dependency-based
coordination hides I/O that would otherwise remain exposed.

%% file: chapter/03_method/method.tex
\section{System Overview}
\label{sec:design_overview}
\input{chapter/03_method/01_overview.tex}

\section{Cross-Stage ViT Reuse}
\label{sec:vit_reuse}
\input{chapter/03_method/02_vit_reuse.tex}

\section{Cross-Stage I/O--Compute Orchestration}
\label{sec:runtime}
\label{sec:scheduler}
\input{chapter/03_method/03_scheduler.tex}


%% file: chapter/03_method/01_overview.tex
\begin{figure}[t]
    \centering
    \includegraphics[width=0.95\columnwidth]{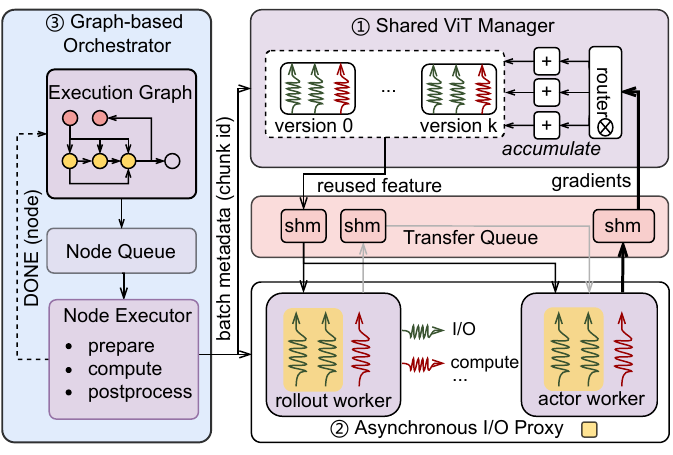}
    \caption{Overview of the cross-stage execution framework.}
    \label{fig:overview}
\end{figure}

Building on the model-operation view in \S~\ref{sec:motivation},
Figure~\ref{fig:overview} presents our system for coordinating encoder reuse,
I/O processing, and dependency-aware execution across stages.
A \textbf{shared ViT manager} supports multiple encoder versions, decouples
execution from stage-specific multimodal invocations, and
makes required ViT results available to compatible operations across stages
(\S~\ref{sec:vit_reuse}); an \textbf{asynchronous I/O proxy} separates
preparation and post-processing from model computation, enabling data handling
to proceed asynchronously and overlap with work across stages
(\S~\ref{sec:io_overlap}); and a \textbf{graph-based orchestrator}, comprising
an offline planner and an event-driven runtime, coordinates their cross-stage
execution. Its planner uses offline task-cost estimates to jointly
choose each operation's chunk count and an execution order that respects data
and control dependencies based on the workflow graph
(\S\S~\ref{sec:execution_graph}--\ref{sec:event_runtime}).
The runtime advances preparation and control operations using shared feature
and gradient availability and compute completion, respectively.

%% file: chapter/03_method/02_vit_reuse.tex
We decouple ViT execution from stage-specific multimodal model invocations to
enable cross-stage computation reuse. Realizing this reuse correctly and
efficiently introduces two challenges.

\noindent\textbf{Preserving training semantics.} Vision encoders may be frozen
or jointly optimized with the language backbone~\cite{li2023blip2,
karamcheti2024prismatic}. Separating ViT execution from
multimodal models makes encoder updates an explicit part of the workflow. To
preserve the training semantics, the system must track the encoder state required
by each operation and coordinate updates with workers that consume its visual
features or, for trainable encoders, return feature gradients.

\noindent\textbf{Managing data and memory overheads.} Decoupling ViT
execution requires visual features and their gradients to be explicitly stored
and exchanged. Because these features are shared across operations, they may
need to remain available across an RL iteration rather than only within a
single micro-batch. For trainable encoders, separating forward from backward
also prolongs the lifetime of intermediate activations needed for gradient
computation, increasing GPU memory use and the risk of out-of-memory (OOM)
failures. Efficient reuse
must therefore avoid redundant feature materialization while managing the
memory cost of retained forward states.

To address these challenges, we design a shared ViT manager that exposes ViT
forward and backward as workflow operations and handles their execution and
data exchange. The controller composes these operations and their dependencies
according to the training algorithm. Figure~\ref{fig:vit_reuse} shows the
manager architecture and how it interacts with other workers.

\subsection{Version-Aware Reuse}
\label{sec:reuse-semantics}

\noindent\textbf{Reuse semantics.} Model operations can share ViT output
features when they use the same visual input, encoder parameters, and
forward-execution settings. Reuse therefore depends on when the ViT parameters
are updated. If the ViT is frozen, its output features can be reused whenever
the same input and forward settings recur. If it is updated once per GRPO
iteration, rollout, old-log-probability computation, and actor update within that
iteration can share features computed with the pre-update ViT. If the ViT is
updated multiple times within an iteration, only operations using the same
parameter state can share features.

\noindent\textbf{Shared ViT forward.} The controller invokes ViT operations
according to the training algorithm and specifies the parameter version each
operation requires. The manager dispatches each invocation to an encoder
instance holding that version. Figure~\ref{fig:vit_reuse}(a) illustrates the
resulting data flow: for a prompt $p$ with visual input $I_p$, a forward
invocation using encoder version $V_t$ computes
$h_{p,t}=\operatorname{ViT}(I_p;V_t)$. The manager publishes its detached
form, $h_{p,t}^{s}=\operatorname{detach}(h_{p,t})$, to the shared store and
returns a reference to the stored features to the controller. The controller
passes this reference to downstream operations, which use it to fetch the
features from the shared store on demand
(\S~\ref{sec:shared-prompt-cache}). Sample metadata also includes an
identifier for the ViT forward pass that produced the shared features.

\noindent\textbf{Extending reuse across updates.} The workflow can further
extend reuse by using different update frequencies for the ViT and LLM. For
example, retaining one encoder version across multiple LLM updates allows
visual features to be reused across those updates, with their feature gradients
accumulated before encoder backward and parameter update. Our reward-
convergence experiment shows reward improvement toward a plateau with this
reuse schedule in the evaluated setting (\S~\ref{sec:eval-correctness},
Figure~\ref{fig:convergence}).

\subsection{Gradient Routing and Aggregation}
\label{sec:gradient-routing}

Decoupling ViT and LLM execution breaks the automatic autograd path from the
LLM computation back to the ViT. For a trainable encoder, feature gradients
produced by LLM backward must therefore be explicitly propagated to the
corresponding ViT forward passes.

\begin{figure}[!t]
    \centering
    \includegraphics[
        width=\columnwidth,
        trim={165bp 438bp 85bp 115bp},
        clip
    ]{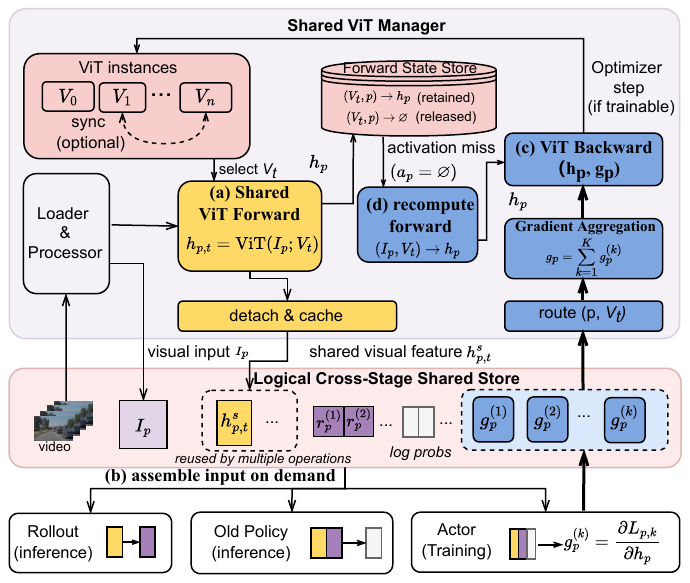}
    \caption{Architecture of the shared ViT manager.}
    \label{fig:vit_reuse}
\end{figure}

\noindent\textbf{Gradient routing and aggregation.} As shown in
Figure~\ref{fig:vit_reuse}(c), LLM backward publishes feature gradients to the
shared store together with computation identifiers carried in sample metadata.
When ViT backward is invoked, the manager uses these identifiers to retrieve
the required gradients and route them to the corresponding encoder computations.

In group-based RL such as GRPO, multiple responses from one prompt can
contribute gradients to the same encoder computation. The manager aggregates
these feature gradients,
\begingroup
\setlength{\abovedisplayskip}{4pt}
\setlength{\belowdisplayskip}{4pt}
\setlength{\abovedisplayshortskip}{3pt}
\setlength{\belowdisplayshortskip}{3pt}
\begin{equation*}
g_{p,t}=\sum_{k=1}^{K}g_{p,t}^{(k)},
\end{equation*}
\endgroup
where $g_{p,t}^{(k)}$ is the $k$-th contribution and $K$ is the number of
contributions. The manager uses $g_{p,t}$ for one encoder backward, which
produces the same parameter gradient as separate backward passes when all
contributions share the same forward state and parameter version and preserve
their original loss weights and normalization~\cite{baydin2018automatic}.

\noindent\textbf{Backward execution and parameter updates.} The manager uses
the aggregated feature gradients to run backward through the corresponding
retained or recomputed ViT forward states (\S~\ref{sec:activation-management}).
The manager batches ViT backward computations independently of LLM
micro-batches, subject to forward-state availability and distributed execution
constraints. This enables operation-specific chunk-count selection
(\S~\ref{sec:graph_scheduling}).

After the required backward passes, the controller calls the manager's update
interface if the algorithm updates the ViT, and synchronizes weights only when
using multiple encoder instances.

\subsection{Reuse-Aware Data Management}
\label{sec:shared-prompt-cache}

Post-training frameworks typically organize data per
response~\cite{transfer_queue,yu2025rlinf,sheng2024hybridflow}. Shared ViT execution
instead allows responses from the same prompt to share visual inputs and
features, avoiding their duplication.

\noindent\textbf{Reference-based data organization.} As shown in
Figure~\ref{fig:vit_reuse}(b), building on TransferQueue~\cite{transfer_queue},
the shared store keeps prompt-level visual inputs $I_p$ and prompt-level
features $h_{p,t}^{s}$ separate from response-level outputs $r_p^{(k)}$ and
their training results. Sample metadata carries references to the
objects rather than embedding their contents, allowing multiple samples and
operations to use the same stored data.

\noindent\textbf{On-demand input assembly.} Each model operation uses the
references in its sample metadata to retrieve the data it needs and assemble
its inputs locally. For example, actor training with shared ViT execution
retrieves only the visual features and response-level fields it needs, rather
than materializing a complete sample with duplicated visual inputs. Workers
cache retrieved objects and fetch only missing data.

\subsection{Forward-State Management}
\label{sec:activation-management}

To manage the GPU memory cost of ViT activations needed for backward, the
manager supports two forward-state strategies, as shown in
Figure~\ref{fig:vit_reuse}(d).

\noindent\textbf{Retention.} After publishing detached visual features, the
ViT instance retains the autograd graph and associated tensors, indexed by the
computation identifier. During backward, the manager uses the aggregated
feature gradients to compute parameter gradients through the retained graph.

\noindent\textbf{Recomputation.} The ViT instance releases forward states after
publishing detached features. When backward becomes ready, it reconstructs the
autograd graph by rerunning ViT on the original inputs and parameter
versions~\cite{chen2016training}.
For $n$ operations over $G$ responses using the same encoder version, execution
without reuse can require up to $nG$ ViT forwards per prompt. Reuse with
retained forward states requires one forward per prompt, saving up to $nG-1$
forwards; recomputation requires two, saving up to $nG-2$. Thus, recomputation
adds only one forward per prompt while retaining most of reuse's compute
savings and reducing activation memory.

%% file: chapter/03_method/03_scheduler.tex
\begin{figure*}[t]
    \centering
    \includegraphics[width=\textwidth]{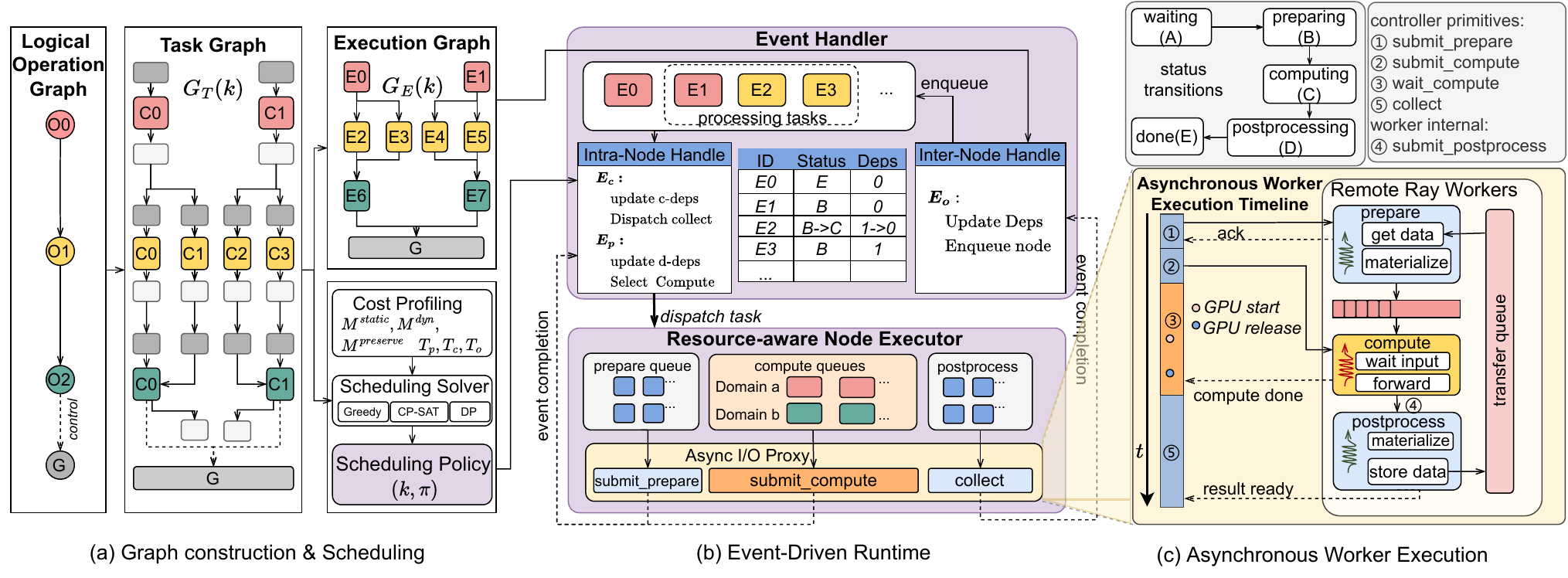}
    \caption{Graph-based I/O--compute orchestration.
    (a) The offline planner selects chunk counts and compute priorities.
    (b) The event-driven runtime tracks dependencies and dispatches ready tasks.
    (c) Workers decouple input preparation and output post-processing from model
    computation.}
    \label{fig:scheduling_runtime}
\end{figure*}

To enable cross-stage I/O--compute overlap and computation interleaving, we
design a graph-based scheduler that coordinates chunk-level tasks across model
operations. Figure~\ref{fig:scheduling_runtime} shows how its components work
together. In (a), the planner expands logical operations into chunk-level tasks
and selects per-operation chunk counts and compute order using profiled costs
and dependencies
(\S~\ref{sec:execution_graph}--\ref{sec:profiling_scheduling}). In (b), the
runtime tracks dependencies and dispatches ready tasks
(\S~\ref{sec:event_runtime}). In (c), worker-side execution separates
preparation and post-processing from model computation and reports task
completion events (\S~\ref{sec:io_overlap}); these events allow the runtime
to advance dependent tasks.

\subsection{Asynchronous I/O Proxy}
\label{sec:io_overlap}

On the worker side, each model operation exposes three functions
(Figure~\ref{fig:scheduling_runtime}(c)): \emph{prepare} retrieves required data and
assembles model inputs; \emph{compute} invokes the model backend; and
\emph{post-process} transforms, aggregates, and publishes outputs for
subsequent operations. Prepare and post-process implement the I/O activities
defined above, including their data transfers. The three functions communicate
through queues that buffer prepared inputs between prepare and compute and computation outputs
between compute and post-process. For the same chunk of inputs, the functions
follow the data-dependency order: prepare, then compute, then post-process. Across
different chunks, they can run concurrently, subject to task dependencies
and resource availability.

On the runtime side, prepare and compute tasks are dispatched asynchronously
to workers. A compute task becomes runnable when its prepared inputs are
available in the queue and its control dependencies are satisfied. The
runtime then invokes it on the model backend. When compute finishes,
\texttt{wait\_compute} returns, allowing the runtime to release the compute
resource and mark the corresponding compute dependencies of successor control
tasks as satisfied. A control task can proceed once its remaining dependencies
are met, even while the worker proceeds with post-processing.
\texttt{collect} waits for post-processing and retrieves its data or metadata
to satisfy successor data dependencies.

\begingroup
\setlength{\parskip}{0pt}
\makeatletter
\renewcommand\paragraph{\@startsection{paragraph}{4}{\z@}%
  {0.7ex}{-1em}%
  {\normalfont\normalsize\bfseries}}
\makeatother

\subsection{Scheduling Space Construction}
\label{sec:execution_graph}

The controller-defined RL workflow specifies dependencies among model and
control operations in an operation-level graph $G_L$. However, $G_L$ does not
capture the finer-grained dependencies needed to schedule prepare, compute,
and post-process tasks across operations. We therefore expand $G_L$ into
fine-grained task graphs under different chunk configurations
(Figure~\ref{fig:scheduling_runtime}(a)) and annotate each task with its
profiled cost.

\paragraph{Cost profiling.} We obtain task execution costs through offline
profiling of each model operation under candidate chunk counts, resource
configurations, and configured ViT retention or recomputation. We measure
prepare, compute, and post-process times ($T_P$, $T_C$, and $T_O$)
and three GPU memory components. \emph{Static memory} ($M^{\mathrm{static}}$)
represents persistent allocations such as model parameters. \emph{Dynamic memory}
($M^{\mathrm{dynamic}}$) is the peak additional memory required during task
execution, excluding existing occupancy. \emph{Preserved memory}
($M^{\mathrm{preserve}}$) accounts for intermediate states retained after a
task completes for use by subsequent operations.
These measurements provide task durations for the scheduling objective and
memory requirements for its feasibility constraints
(\S~\ref{sec:profiling_scheduling}).
The planner uses these measured durations without explicitly modeling
interference between concurrently executing tasks.

\paragraph{Task graph construction.} As shown in
Figure~\ref{fig:scheduling_runtime}(a), we expand each model operation in
$G_L$ according to its input data partitions. Under a chunk configuration
$\mathbf{k}=(k_1,\ldots,k_N)$, model operation $u$ is expanded into $k_u$
independent tasks, each processing a distinct chunk of its input data. Each
task is then decomposed into prepare, compute, and post-process tasks, linked
in that order. Control operations remain as single tasks.
After expansion, we construct dependencies among the resulting tasks using
the following rules to obtain the final task graph
$G_T(\mathbf{k})=(V_T(\mathbf{k}),E_T(\mathbf{k}))$.

\par\vspace{0.4ex}
\noindent\textit{Data dependencies.} For each data-dependency edge
$(u,v)$ in $G_L$, we connect the post-process tasks expanded from
$u$ to the prepare tasks expanded from $v$ according to their input--output
relationships. A downstream prepare task depends only on the upstream
post-process tasks that produce its required inputs. Different data partitions
may turn one logical dependency into one-to-many or many-to-one task
dependencies. For tasks expanded from the same model operation, we connect
prepare to compute and compute to post-process when they process the same
input chunk. Tasks processing different input chunks have no data dependencies
on one another.

\par\vspace{0.4ex}
\noindent\textit{Control dependencies.} For each control-dependency edge
$(u,v)$ in $G_L$, we connect the corresponding compute tasks and control task
after expansion, leaving prepare and post-process tasks outside this control
dependency. Thus, downstream preparation can proceed before control
completion, while upstream post-processing can overlap with the control task,
subject to their data dependencies.

\par\vspace{0.4ex}
\noindent\textit{Resource and cost assignments.} Each compute task inherits
the compute resources assigned to its model operation. Prepare
tasks expanded from the same operation share its assigned prepare CPU
resource, while prepare tasks from different operations use separate CPU
resources. The same allocation rule applies to post-process tasks. Control tasks use
the execution resources required by their original operations. For each task,
we query the offline profiles using its operation, execution phase, resource
configuration, and chunk batch size to obtain its duration and memory
requirements. Task $i$ is annotated with its execution resource $r_i$,
duration $d_i$, and memory requirements for schedule optimization.

\par
\endgroup

\begingroup
\setlength{\parskip}{0pt}
\setlength{\abovedisplayskip}{5pt}
\setlength{\belowdisplayskip}{5pt}
\setlength{\abovedisplayshortskip}{3pt}
\setlength{\belowdisplayshortskip}{3pt}
\setlength{\jot}{2pt}
\makeatletter
\renewcommand\subsection{\@startsection{subsection}{2}{\z@}%
  {-1.3ex}{0.5ex}%
  {\normalfont\large\bfseries}}
\renewcommand\paragraph{\@startsection{paragraph}{4}{\z@}%
  {0.7ex}{-1em}%
  {\normalfont\normalsize\bfseries}}
\makeatother

\subsection{Joint Schedule Optimization}
\label{sec:profiling_scheduling}
\label{sec:graph_scheduling}

Chunk partitioning changes task costs and dependencies, while execution order
determines the resulting overlap. We therefore jointly select per-operation
chunk counts and task execution order to minimize predicted iteration time.

\paragraph{Optimization formulation.} Let $\mathcal{K}$ be the set of
candidate chunk configurations, each of which determines a cost-annotated
task graph $G_T(\mathbf{k})$. We define a schedule as
$S=(\mathbf{k},\mathbf{s},\mathbf{e})$, with task start and completion times
$\mathbf{s}$ and $\mathbf{e}$:
\begin{align}
\min_{\mathbf{k},\mathbf{s},\mathbf{e}}\quad
    & \max_{i\in V_T(\mathbf{k})}e_i,
        \label{eq:sched-objective}\\
\mathrm{s.t.}\quad
    & \mathbf{k}\in\mathcal{K},
        \label{eq:sched-config}\\
    & e_i=s_i+d_i,\quad s_i\geq 0,
        && \forall i\in V_T(\mathbf{k}),
        \label{eq:sched-duration}\\
    & s_j\geq e_i,
        && \forall(i,j)\in E_T(\mathbf{k}),
        \label{eq:sched-dependency}\\
    & [s_i,e_i)\cap[s_j,e_j)=\varnothing,
        && \forall i,j\in V_T(\mathbf{k}):\ i\ne j,\ r_i=r_j.
        \label{eq:sched-resource}
\end{align}
Constraints~\eqref{eq:sched-config}--\eqref{eq:sched-resource}
restrict the chunk configuration, relate task start and completion times,
and enforce task dependencies and exclusive resource use.

The planner also checks GPU memory capacity in the profiled model. For compute
task $i$ on GPU worker $w$, let $L_w(s_i;S)$ contain completed tasks whose
preserved states remain live at its scheduled start $s_i$. Modeled occupancy
plus the task's peak additional memory must fit within GPU capacity:
\begin{equation}
M_w^{\mathrm{static}}
+\sum_{j\in L_w(s_i;S)}M_j^{\mathrm{preserve}}
+M_i^{\mathrm{dynamic}}
\leq M_w^{\mathrm{capacity}}.
\label{eq:sched-memory}
\end{equation}
Preserved states are released after the last operation that requires them
completes.

\paragraph{Schedule generation.} For each chunk configuration, the planner
constructs its task graph and searches execution orders under the stated
constraints using Greedy, CP-SAT~\cite{perron2023cpsat}, or a specialized
dynamic programming (DP) solver for colocated execution. It selects the feasible
schedule with the lowest predicted makespan. To limit the search space,
preliminary profiling with uniform chunk counts identifies a promising
granularity, around which the planner varies per-operation chunk counts.

From the selected schedule
$S^*=(\mathbf{k}^*,\mathbf{s}^*,\mathbf{e}^*)$, we extract the runtime policy
$(\mathbf{k}^*,\pi_C^*)$. Here, $\pi_C^*$ is the compute ordering derived from
scheduled start times on each compute resource. Profiling and
planning occur offline, and the policy is reused across RL iterations with
the same workload and resource configuration.

\input{chapter/04_experiments/figures/e2e_analysis_float.tex}

\subsection{Event-Driven Runtime}
\label{sec:event_runtime}

The runtime uses $\mathbf{k}^*$ to determine each model operation's execution
granularity and $\pi_C^*$ as priorities for its compute tasks. As shown in
Figure~\ref{fig:scheduling_runtime}(b), it consists of an execution graph,
an event handler, and a resource-aware node executor.

\paragraph{Execution graph.} The operation graph contains model operations,
such as ViT forward and LLM generation, and control operations, such as rollout
sleep and weight synchronization. Applying the first expansion step in
\S~\ref{sec:execution_graph}, we partition each model operation into
chunk-level nodes according to $\mathbf{k}^*$, while each control operation
remains a single node. The resulting graph retains data and control
dependencies, which the event handler uses to advance each node's phases.

\paragraph{Event handler.} The handler processes both task-queue entries and
completion events. For each node dequeued from the task queue, the handler
dispatches tasks to the node executor according to its operation type. For a
model operation, it marks the node as preparing and dispatches a prepare task.
For a control operation, it marks the node as computing and dispatches its
compute task directly. Completion events
update these states and use the execution graph to release dependent tasks:

\begin{itemize}[leftmargin=1.5em,itemsep=1pt,topsep=2pt,parsep=0pt,partopsep=0pt]

\item \textit{Prepare completion ($E_P$).} Updates the node's data
dependencies (d-deps).
If all its d-deps and control dependencies (c-deps) are satisfied, the handler dispatches
its compute task to the node executor for the corresponding compute resource.

\item \textit{Compute completion ($E_C$).} For model operations, the handler
dispatches a \texttt{collect} task to the node executor to await
post-processing and retrieve outputs. It also updates the c-deps of successor
control operations. Once all predecessor computations required by a control
operation have completed, its node is added to the task queue.
When a control operation completes, the handler clears its successors'
corresponding c-deps. For each successor whose d-deps and c-deps are all
satisfied, it dispatches the compute task to the node executor.

\item \textit{Post-process completion ($E_O$).} The handler satisfies the
data dependencies of successor task nodes that consume the post-process
outputs and adds those with all required data available to the task queue.

\end{itemize}

\paragraph{Node executor.} The executor carries out tasks dispatched by the
event handler through the asynchronous worker interfaces in
\S~\ref{sec:io_overlap}. It handles prepare and \texttt{collect} tasks
independently of compute. When a compute resource is available, the executor
runs the highest-priority ready task under $\pi_C^*$ and releases the resource
upon completion. Higher-priority tasks that are not ready do not block
execution. Memory checks are confined to offline planning; configured
recomputation (\S~\ref{sec:activation-management}) reduces retained ViT states
at runtime. The executor reports phase completion events to the handler to
advance subsequent tasks.
\par
\endgroup

%% file: chapter/04_experiments/figures/e2e_analysis_float.tex
\begin{figure*}[!t]
  \centering
  \includegraphics[width=0.98\textwidth]{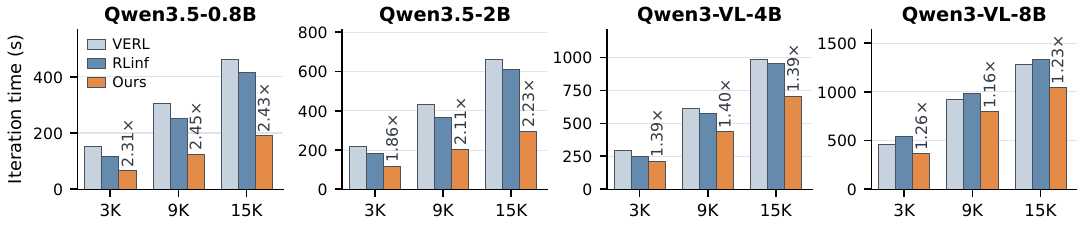}
  \caption{Dense-model iteration time and speedup over VERL on 16 GPUs.}
  \label{fig:e2e-main}
\end{figure*}

%% file: chapter/04_experiments/experiments.tex
\input{chapter/04_experiments/00_setup.tex}

\input{chapter/04_experiments/01_end_to_end.tex}

\input{chapter/04_experiments/02_ablation.tex}

\input{chapter/04_experiments/03_vit_reuse.tex}

\input{chapter/04_experiments/04_io_compute_overlap.tex}
\input{chapter/04_experiments/05_scalability.tex}

\input{chapter/04_experiments/06_correctness.tex}

%% file: chapter/04_experiments/00_setup.tex
\setcounter{topnumber}{1}
We evaluate end-to-end performance (\S~\ref{sec:eval-e2e}), analyze the
effectiveness of individual optimizations
(\S\S~\ref{sec:eval-ablation}--\ref{sec:eval-overlap}), and assess
scalability and training correctness (\S~\ref{sec:eval-scale}).

\subsection{Experimental Setup}
\label{sec:eval-setup}

\begin{table}[t]
  \vspace{4pt}
  \centering
  \caption{Model and workload configurations. L/H denotes layers/hidden size,
  M denotes millions of parameters, DS denotes DeepStack, and Merger denotes
  PatchMerger.}
  \label{tab:model_config}
  \label{tab:workload_config}
  \footnotesize
  \textbf{(a) Model configurations}\par\vspace{2pt}
  \setlength{\tabcolsep}{3pt}
  \begin{tabular*}{\columnwidth}{@{\extracolsep{\fill}}lccccc@{}}
    \toprule
    Model & ViT (L/H) & ViT (M) &
    LLM (L/H) & LLM (M) & Fusion \\
    \midrule
    2B & 24/1024 & 331.42 & 24/2048 & 1942.65 & Merger \\
    4B & 24/1024 & 415.35 & 36/2560 & 4022.47 & Merger+DS \\
    \bottomrule
  \end{tabular*}
  \par\vspace{3pt}
  \textbf{(b) Input sizes and per-iteration data volumes}\par\vspace{2pt}
  \setlength{\tabcolsep}{2pt}
  \begin{tabular*}{\columnwidth}{@{\extracolsep{\fill}}lcc@{\hspace{8pt}}cc@{\hspace{8pt}}cc@{}}
    \toprule
    Input & \multicolumn{1}{c}{Visual} & \multicolumn{1}{c}{Raw}
          & \multicolumn{2}{c}{\shortstack{Features (est.)\\(GiB)}}
          & \multicolumn{2}{c}{\shortstack{Returned Gradients\\(GiB)}} \\
    \cmidrule(lr){4-5}\cmidrule(lr){6-7}
          & \multicolumn{1}{c}{Tokens} & \multicolumn{1}{c}{(MB/prompt)}
          & \multicolumn{1}{c}{2B} & \multicolumn{1}{c}{4B}
          & \multicolumn{1}{c}{2B} & \multicolumn{1}{c}{4B} \\
    \midrule
    3K & 2,864 & 94.92 & 0.35 & 1.76 & 5.63 & 28.13 \\
    9K & 9,200 & 94.92 & 1.13 & 5.63 & 18.00 & 90.00 \\
    15K & 15,068 & 94.92 & 1.84 & 9.21 & 29.47 & 147.36 \\
    \bottomrule
  \end{tabular*}
  \par\vspace{4pt}
\end{table}

\paragraph{Hardware.}
Our experiments use up to eight nodes, each equipped with eight NVIDIA RTX
A6000 GPUs (48~GB each),
two Intel Xeon Platinum 8358 CPUs (64 physical cores), and 503~GiB of host
memory per node. GPUs use NVLink and PCIe; nodes communicate over 200~Gbps HDR
InfiniBand via ConnectX-6.

\paragraph{Software and Execution Configuration.}
Our system builds on VERL~\cite{sheng2024hybridflow} with TransferQueue
\cite{transfer_queue,han2025asyncflow} for direct worker-to-worker data transfer.
We refer to this baseline as VERL throughout the evaluation. We use vLLM for
rollout and FSDP for policy training.
The vLLM tensor-parallel degree is 1 for dense models and 4 for MoE models.
Execution is colocated and resource allocations stay
fixed within each experiment.

\paragraph{Models and Training Algorithm.}
We evaluate four dense models---Qwen3.5-0.8B/2B and
Qwen3-VL-4B-Instruct/8B-Instruct---and two MoE models,
Qwen3-VL-30B-A3B and Qwen3.5-35B-A3B~\cite{qwen3_vl,qwen35}.
Table~\ref{tab:model_config}(a) summarizes the 2B and 4B architectures used in
the mechanism analyses.
Training uses GRPO~\cite{Deepseekmath} with 32 prompts and 16 responses per
prompt, yielding 512 samples per iteration. The main experiments train both
the ViT and LLM with one policy update per iteration.

\paragraph{Workloads.}
Workloads use autonomous-driving videos from Alpamayo~\cite{alpamayo_recipes}.
Each prompt has 16 frames and a 100--200-token instruction; the model
generates at most 128 tokens for trajectory prediction, with waypoint-deviation
rewards. Visual input length ranges from 3K to 15K tokens. Here, visual tokens
refer to the merged visual features fed into the LLM, rather than the patch
tokens processed by the ViT. Table~\ref{tab:workload_config}(b) reports input
sizes and per-iteration data volumes for 32 prompts and 512 responses.
Features comprise ViT outputs, including DeepStack features, for unique
prompts; gradients are those returned by LLM backward before encoder-side
aggregation.

\paragraph{Measurement Methodology.}
We measure end-to-end iteration time over repeated RL iterations, excluding
warmup. Reported times are means, with error bars indicating standard
deviations where shown. Speedup is the baseline's mean iteration time divided
by ours under the same workload and resources.

\begin{figure}[!t]
  \centering
  \includegraphics[width=\linewidth]{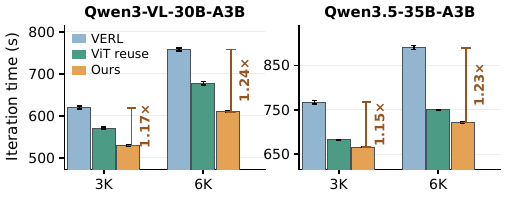}
  \caption{MoE iteration time and speedup over VERL on 16 GPUs.
  Error bars show standard deviations.}
  \label{fig:e2e-moe}
\end{figure}

\newsavebox{\ablationresultbox}
\sbox{\ablationresultbox}{%
\begin{minipage}{\columnwidth}

  \centering
  \includegraphics[width=\linewidth]{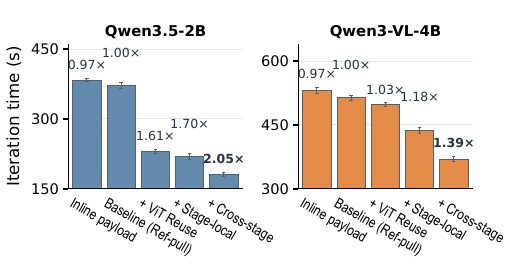}
  \captionof{figure}{Cumulative ablation on two nodes (16 GPUs). Bars show mean iteration
  times with standard-deviation error bars; speedups use the Ref-pull baseline.}
  \label{fig:ablation}

\end{minipage}}

\input{chapter/04_experiments/figures/vit_reuse_analysis_float.tex}

%% file: chapter/04_experiments/figures/vit_reuse_analysis_float.tex
\begin{figure*}[!t]
  \centering
  \includegraphics[width=\textwidth]{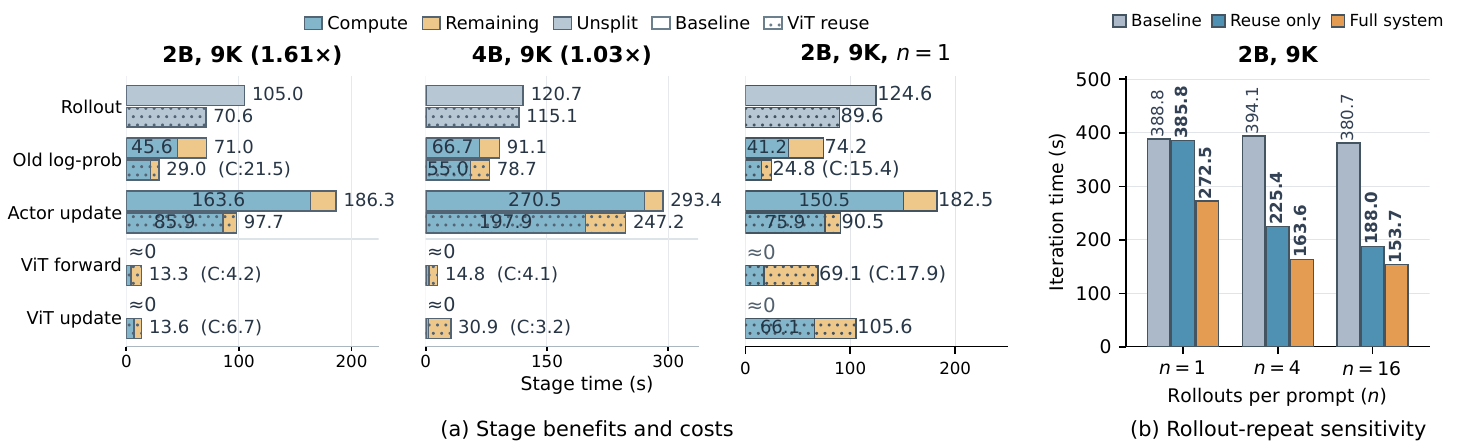}
  \caption{ViT reuse on 16 GPUs. (a) Stage times split into compute and
  remaining overhead; rollout is unsplit. Baseline ViT time is included in
  each stage. (b) Iteration time versus responses per prompt $n$, with 512
  responses per iteration.}
  \label{fig:vit-reuse-stages}
\end{figure*}

%% file: chapter/04_experiments/01_end_to_end.tex
\subsection{End-to-End Performance}
\label{sec:eval-e2e}

\begingroup
\makeatletter
\renewcommand\paragraph{\@startsection{paragraph}{4}{\z@}%
  {0.7ex}{-1em}%
  {\normalfont\normalsize\bfseries}}
\makeatother

\paragraph{Baselines.}
We compare our system against two RL post-training systems.
\textbf{VERL} uses TransferQueue for direct worker-to-worker data transfer,
avoiding centralized forwarding of large intermediate data. It serves as our
controlled baseline without cross-stage ViT
reuse or I/O--compute overlap. \textbf{RLinf}~\cite{yu2025rlinf} decouples
data movement from centralized workflow control through adaptive peer-to-peer
communication and asynchronous data channels.

\begin{figure}[!t]
  \centering
  \usebox{\ablationresultbox}
\end{figure}

\begin{figure}[t]
  \centering
  \includegraphics[width=\columnwidth]{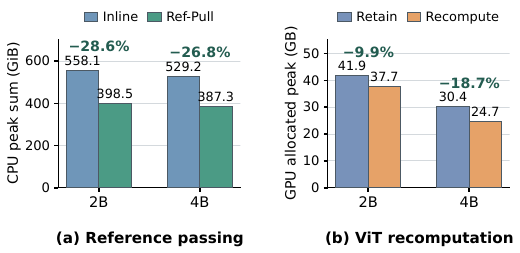}
  \caption{Memory usage with reference passing and ViT
  recomputation. (a) Summed per-node peak CPU memory. (b) Peak allocated GPU
  memory.}
  \label{fig:vit-memory}
\end{figure}

\paragraph{Dense Models.}
Figure~\ref{fig:e2e-main} compares end-to-end iteration time for four dense
models and three visual input lengths. Our system
outperforms both baselines in all 12 configurations, achieving
1.16--2.45$\times$ speedup over VERL.
Speedups are larger for smaller backbones: 2.31--2.45$\times$ for 0.8B and
1.86--2.23$\times$ for 2B, versus 1.39--1.40$\times$ for 4B and
1.16--1.26$\times$ for 8B. These gains are consistent with the larger relative
ViT cost in smaller backbones, where eliminating redundant visual encoding
yields greater end-to-end speedups. For 8B, retaining ViT forward states
increases GPU memory pressure at 9K, reducing speedup from 1.26$\times$
at 3K to 1.16$\times$. At 15K, retention causes OOM. On-demand forward
recomputation releases this memory and avoids OOM. Although it adds an encoder
forward pass, reduced memory pressure accelerates other stages, outweighing
the recomputation overhead and restoring speedup to 1.23$\times$
(\S~\ref{sec:eval-vit}).

\paragraph{Mixture-of-Experts Models.}
We evaluate Qwen3-VL-30B-A3B and Qwen3.5-35B-A3B.
Figure~\ref{fig:e2e-moe} shows 1.15--1.24$\times$ speedup across 3K and 6K
visual inputs. Although the MoE models contain 30B--35B parameters, they activate only
about 3B parameters per token~\cite{qwen3_vl,qwen35}; their language-model
computation therefore grows less than total parameter count suggests, leaving
room to reduce redundant visual encoding.
\par
\endgroup

%% file: chapter/04_experiments/02_ablation.tex
\subsection{Ablation Study}
\label{sec:eval-ablation}

We evaluate 2B and 4B at 9K visual tokens using VERL (Ref-pull) as the
baseline. An inline-payload variant embeds data directly in samples to provide
a comparison for reference-based data management
(\S~\ref{sec:shared-prompt-cache}). Figure~\ref{fig:ablation} shows that
Ref-pull reduces iteration time by approximately 3\% relative to this variant
for both models.
Relative to Ref-pull, ViT reuse (\S~\ref{sec:vit_reuse}) achieves
1.61$\times$ and 1.03$\times$ speedups for 2B and 4B, respectively.
Adding Stage-local I/O--compute overlap raises these cumulative speedups to
1.70$\times$ and 1.18$\times$. Cross-stage overlap
(\S~\ref{sec:runtime}) further raises them to 2.05$\times$ and
1.39$\times$, yielding an additional 1.20$\times$ and 1.18$\times$
improvement over Stage-local execution.
Further analysis appears in \S\S~\ref{sec:eval-vit}--\ref{sec:eval-overlap}.


\input{chapter/04_experiments/figures/overlap_analysis_float.tex}

%% file: chapter/04_experiments/figures/overlap_analysis_float.tex
\begin{figure*}[!t]
  \centering
  \includegraphics[width=\textwidth]{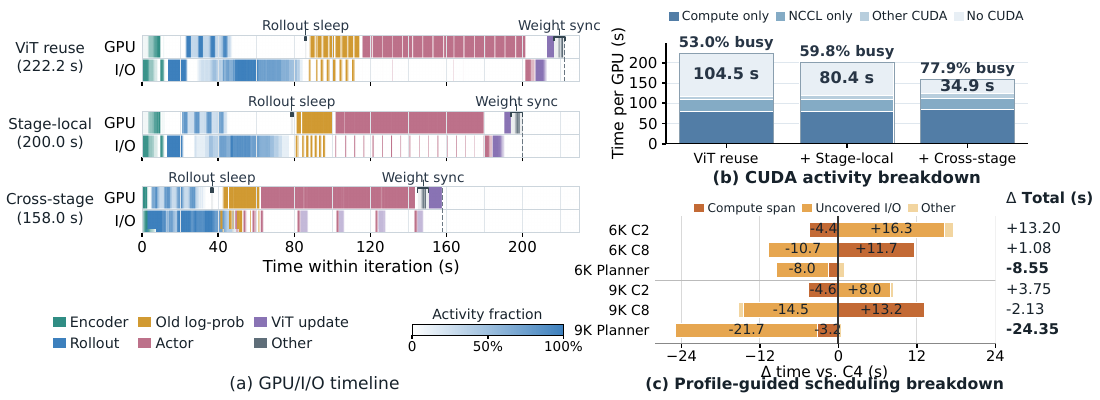}
  \caption{GPU/I/O activity and scheduling effects. (a) Timelines in 50-ms
  bins: I/O tracks show preparation and post-processing activity; color
  indicates stage, intensity indicates coverage across 16 GPUs,
  and stripes indicate concurrent cross-stage I/O. (b) CUDA activity.
  (c) Full-iteration differences from C4 for 4B/6K and 9K on 32 GPUs.}
  \label{fig:cuda-activity}
\end{figure*}

%% file: chapter/04_experiments/03_vit_reuse.tex
\subsection{ViT Reuse: Benefits and Overheads}
\label{sec:eval-vit}

We analyze ViT reuse gains and overheads across models and rollout repeat
counts.

\paragraph{Computation Savings and Exposed Overheads.}
Figure~\ref{fig:vit-reuse-stages}(a) compares the time spent in each stage
with Ref-pull and ViT reuse, without I/O--compute overlap. For the 2B
model at 9K visual tokens, ViT reuse reduces rollout time
from 105.0 to 70.6~s, old-log-probability
computation from 71.0 to 29.0~s, and actor update
from 186.3 to 97.7~s, achieving an overall 1.61$\times$
speedup.

In contrast, the 4B model achieves only a 1.03$\times$
speedup. Besides its smaller relative ViT computation
cost, the 4B model incurs greater overhead from moving
and managing shared visual features. With DeepStack~\cite{qwen3_vl},
4B produces 5.63~GiB of visual features and 90.00~GiB of feature gradients
per iteration, both approximately five times the corresponding 2B volumes
(Table~\ref{tab:workload_config}(b)).
These larger data volumes introduce additional overhead
that offsets part of the computation savings.

Figure~\ref{fig:vit-reuse-stages}(b) varies the number of responses per
prompt $n$, keeping the total number of responses fixed at 512.
At $n=1$, the 512 responses correspond to 512 distinct prompts, increasing
visual-data processing and transfer costs. ViT reuse reduces
old-log-probability compute time from 41.2 to 15.4~s and actor-update compute
time from 150.5 to 75.9~s (Figure~\ref{fig:vit-reuse-stages}(a)). However,
these reductions are partly offset by the separated ViT update, which takes
105.6~s of wall time and includes forward recomputation, which costs 21.0~s
per GPU. Without I/O--compute overlap, data processing, transfers, and the
separate ViT update offset the time saved in the other stages, leaving little
end-to-end speedup.

\paragraph{Memory Overheads and Optimizations.}
Ref-pull reduces summed per-node peak CPU memory by 28.6\% for 2B and 26.8\%
for 4B (Figure~\ref{fig:vit-memory}(a)). On-demand recomputation
(\S~\ref{sec:activation-management}) reduces peak allocated GPU memory by
9.9\% and 18.7\%, respectively (Figure~\ref{fig:vit-memory}(b)), at the cost
of one extra encoder forward per unique prompt. With 512 responses per
iteration, $n=16$ requires recomputing visual inputs for 32 unique prompts,
whereas $n=1$ requires 512. The corresponding recomputation overhead is
1.02~s and 21.0~s per GPU, respectively.

%% file: chapter/04_experiments/04_io_compute_overlap.tex
\subsection{Cross-Stage I/O--Compute Overlap}
\label{sec:eval-overlap}

\begin{table}[!t]
  \vspace{4pt}
  \centering
  \caption{Iteration time (s) on 32 GPUs. C2/C4/C8 use fixed chunk counts.
  Planner reports predicted DAG and measured iteration times; Gain is relative
  to the fastest fixed configuration (bold).}
  \label{tab:planner-fixed-chunk}
  \small
  \renewcommand{\arraystretch}{1.05}
  \setlength{\tabcolsep}{1.5pt}
  \input{chapter/04_experiments/figures/8.planner/planner_fixed_chunk_table.tex}
  \par\vspace{4pt}
\end{table}

We evaluate cross-stage I/O--compute overlap and the additional benefits of
profile-guided scheduling.

\paragraph{Effectiveness of Cross-Stage Overlap.}
For 2B at 9K visual tokens on two nodes, we compare three configurations built
upon ViT reuse: Reuse Only, Stage-local, and
Cross-stage. Stage-local overlaps I/O with
computation within individual stages,
whereas Cross-stage extends overlap across
stage boundaries.

Figure~\ref{fig:cuda-activity}(a) shows that Stage-local reduces iteration
time from 222.2 to 200.0~s, but leaves substantial gaps near stage boundaries.
Around 45--80~s, rollout computation has largely finished, yet the stage-level
barrier prevents old-log-probability computation from starting until the
remaining rollout I/O completes. Cross-stage separates computation completion
from output availability: rollout computation completion can release the
required synchronization, while each old-log-probability chunk can prepare
its inputs as soon as the corresponding rollout outputs become available.
Once preparation and synchronization complete, its computation starts without
waiting for the remaining rollout I/O. This overlap reduces iteration time
to 158.0~s and increases the CUDA-active fraction from 53.0\% with Reuse Only
to 77.9\% (Figure~\ref{fig:cuda-activity}(b)).

The remaining major GPU execution gaps are
associated with two necessary synchronization
operations: rollout sleep (1.09~s) and weight
synchronization (5.66~s), as annotated in
Figure~\ref{fig:cuda-activity}(a).

\paragraph{Fixed vs. Profile-Guided Scheduling.}
Within the same cross-stage framework, fixed scheduling uses uniform chunk
counts of 2, 4, or 8 and a predefined compute order. The planner selects
per-operation counts from $\{1,2,4,8\}$ and a dependency-aware compute order
using profiled costs (\S~\ref{sec:profiling_scheduling}).

On four nodes, planning improves five of six workloads by 0.46--9.46\% over
the best fixed configuration, but is 7.38\% slower for 2B/3K
(Table~\ref{tab:planner-fixed-chunk}). Figure~\ref{fig:cuda-activity}(c)
compares 4B/6K and 9K against C4: compute spans cover model and rollout-engine
activity; uncovered I/O is observed prepare/post-process time outside compute or control activity.
At 6K/9K, C8 saves 10.7/14.5~s of uncovered I/O but adds 11.7/13.2~s of
compute span. Planner reduces iteration time by 8.55/24.35~s overall.
These results illustrate that scheduling must balance compute and I/O costs
rather than minimize uncovered I/O alone.

%% file: chapter/04_experiments/figures/8.planner/planner_fixed_chunk_table.tex
\begin{tabular*}{\columnwidth}{@{\extracolsep{\fill}}llrrrrrr@{}}
\toprule
\raisebox{-.65\baselineskip}{Model} & \raisebox{-.65\baselineskip}{Input} & \multicolumn{3}{c}{Fixed chunk} & \multicolumn{2}{c}{Planner} & \raisebox{-.65\baselineskip}{Gain} \\
\cmidrule(lr){3-5}\cmidrule(lr){6-7}
 & & C2 & C4 & C8 & Predicted & Measured & \\
\midrule
2B & 3K & \textbf{51.25} & 54.02 & 64.71 & 47.43 & 55.03 & -7.38\% \\
 & 6K & 71.18 & \textbf{70.35} & 79.68 & 63.97 & 70.02 & 0.46\% \\
 & 9K & 98.63 & \textbf{92.83} & 100.75 & 83.78 & 91.60 & 1.32\% \\
\addlinespace[4pt]
4B & 3K & 98.63 & \textbf{98.05} & 102.05 & 80.42 & 92.94 & 5.21\% \\
 & 6K & 168.08 & \textbf{154.88} & 155.95 & 128.71 & 146.33 & 5.52\% \\
 & 9K & 240.90 & 237.15 & \textbf{235.03} & 191.94 & 212.80 & 9.46\% \\
\bottomrule
\end{tabular*}

%% file: chapter/04_experiments/05_scalability.tex
\subsection{Scalability and Training Correctness}
\label{sec:eval-scale}
\label{sec:eval-correctness}

\begin{figure}[t]
  \centering
  \includegraphics[width=\columnwidth,trim={0bp 4bp 0bp 3bp},clip]{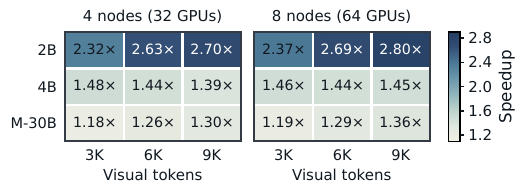}
  \caption{End-to-end speedup on 32 and 64 GPUs. M-30B denotes Qwen3-VL-30B-A3B.}
  \label{fig:four-node-speedup}
\end{figure}

\paragraph{Scalability.}
We evaluate weak scaling from four to eight nodes (32 to 64 GPUs), increasing
prompts per iteration from 32 to 64 with 16 responses each. Using fixed
four-chunk cross-stage execution without profile-guided planning,
speedups over the non-reuse baseline are 2.32--2.80$\times$ for 2B,
1.39--1.48$\times$ for 4B, and 1.18--1.36$\times$ for Qwen3-VL-30B-A3B
(Figure~\ref{fig:four-node-speedup}). Scaling from 32 to 64 GPUs while doubling
the batch size increases our system's throughput by 1.69--1.86$\times$.

%% file: chapter/04_experiments/06_correctness.tex
\begin{figure}[t]
  \centering
  \includegraphics[width=\columnwidth,trim={0bp 5bp 0bp 5bp},clip]{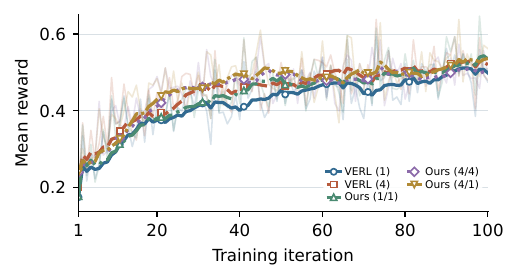}
  \caption{Training reward over 100 iterations. Thin, faint lines show mean
  reward at each iteration; thick lines show moving averages over the current
  and previous nine iterations.}
  \label{fig:convergence}
\end{figure}

\paragraph{Training correctness.}
We compare training reward over 100 iterations for VERL with one or four
updates per iteration and ViT reuse (Ours) with LLM/ViT update counts of
1/1, 4/4, or 4/1, using one run per configuration.
All five configurations show increasing reward that tends to stabilize,
with mean rewards of 0.499--0.536 over the final ten iterations
(Figure~\ref{fig:convergence}). Encoder reuse yields similar reward
trajectories and final rewards to VERL, indicating that it preserves
convergence behavior under the evaluated update schedules.

%% file: chapter/05_related_work/related_work.tex
\paragraph{RL-Based Post-Training Systems.}

RL post-training systems combine inference and training into iterative
workflows. Early systems include DeepSpeed-Chat, OpenRLHF, and NeMo-Aligner
\cite{yao2023deepspeedchat,hu2024openrlhf,shen2024nemoaligner}. Later work
optimizes resource placement and parallelism across rollout and training
(ReaL, Puzzle, VERL, StreamRL, and RLinf)
\cite{mei2024realhf,lei2024puzzle,sheng2024hybridflow,stream_rl,yu2025rlinf}.
Other systems mitigate rollout stragglers, overlap reward or reference
inference, or coordinate synchronization and resource use
\cite{gao2025rollpacker,zhong2024rlhfuse,lu2025rollflash,sheng2025laminar,
qin2025seer,tan2026orchestrl}. These efforts improve stage scheduling,
placement, and workflow execution. Our work complements them by reusing ViT
computation across RL operations and scheduling data handling and computation
across actual operation dependencies.

\paragraph{MLLM Training Systems.}

Multimodal training systems exploit the different execution characteristics of
vision encoders and language backbones through component placement and
parallelism, including DistMM, Optimus, DistTrain, and MegaScale-Omni
\cite{huang2024distmm,feng2024optimus,zhang2024disttrain,xue2026megascaleomni}.
OrchMLLM and related work address modality-aware load balance and data transfer
between components~\cite{zheng2025orchmllm,karnati2026heterogeneous}. GraphPipe
exposes layer-level parallelism, while Cornstarch accounts for frozen-encoder
execution when partitioning training pipelines
\cite{jeon2024graphpipe,jang2025cornstarch}. These systems optimize MLLM
execution within a training workflow; our work targets reuse and I/O--compute
coordination across RL stages.

\paragraph{I/O Scheduling and Optimization.}

Data-pipeline systems such as FastFlow and MegaScale-Data improve ingestion for
large-scale training~\cite{um2023fastflow,zhao2026megascale_data}. For RL,
FlexRL distributes data loading and preprocessing, while the Alpamayo recipe
uses node-level prefetching~\cite{wang2026flexrl,alpamayo_recipes}. AsyncFlow,
TransferQueue, and RLinf provide data-transfer or worker-decoupling
infrastructure~\cite{han2025asyncflow,transfer_queue,yu2025rlinf}; Mooncake and
LMCache focus on inference KV-cache management
\cite{zhang2024mooncake,lmcache2025}. We build on such data-management
infrastructure and contribute workflow-level orchestration: separate completion
events expose data-processing and compute readiness so a task graph can schedule
them across stages by dependency.

%% file: chapter/06_conclusion/conclusion.tex
We presented StageFlow, a cross-stage execution framework for open-loop VLA RL
post-training. Version-aware encoder reuse eliminates redundant visual
computation while preserving training semantics, and graph-based I/O--compute
orchestration coordinates I/O and computation across stages. StageFlow achieves
up to $2.80\times$ speedup over VERL+TQ and $2.17\times$ over RLinf. Our evaluation focuses on open-loop
VLA workloads with relatively regular execution patterns. Future work will
explore computation reuse and I/O--compute interactions in irregular RL
workloads and adapt execution to workload dynamics.

%% file: chapter/appendix/appendix.tex
\input{chapter/appendix/00_encoder_reuse_performance.tex}
\input{chapter/appendix/01_rl_workflow_and_modes.tex}
\input{chapter/appendix/02_motivation_characterization.tex}
\input{chapter/appendix/03_gradient_aggregation_proof.tex}
\input{chapter/appendix/04_scheduling_algorithms.tex}
\input{chapter/appendix/05_additional_experiments.tex}

\input{chapter/appendix/06_implementation_and_usage.tex}

%% file: chapter/appendix/00_encoder_reuse_performance.tex
\section{Encoder Reuse Performance Analysis}
\label{app:exp-config}
This section supports the model-dependent gains in \S~\ref{sec:eval-vit}.
It distinguishes encoder computation cost, the fraction that can be removed
by reuse, and the overheads that limit end-to-end benefit.

\subsection{Analytical ViT-to-LLM Compute Ratio}\label{app:model-ratio}
\label{app:vit-llm-compute-ratio}

We use a simplified Transformer model to compare the forward computation
of the visual encoder (ViT) and language backbone (LLM). All backbone layers
are modeled as full causal-attention layers, including those of hybrid
architectures; architecture-specific attention operators and output gates
are omitted. The estimates therefore describe a common reference model,
not the exact FLOPs of each deployed architecture. We count one multiply--add as two
FLOPs and focus on the dominant matrix multiplications in Transformer blocks.
Lower-order operations such as normalization, bias addition, and element-wise
activation are omitted.

\paragraph{Visual-token organization.}
Suppose an input sample contains $M$ images. Let $N_i$ denote the number of
visual tokens contributed by image $i$ after vision-token merging. The total
number of visual tokens consumed by the LLM is

\begin{equation}
N=\sum_{i=1}^{M}N_i.
\label{eq:merged-visual-tokens}
\end{equation}

Let $s$ denote the spatial merge size. With an $s\times s$ merge, each token
consumed by the LLM corresponds to approximately $s^2$ tokens inside the ViT.
Thus, image $i$ contains $s^2N_i$ ViT tokens and the encoder processes $s^2N$
tokens in total. The dense models considered in this analysis use $s=2$.

\paragraph{ViT forward computation.}
Let $L_v$, $d_v$, and $d_{\mathrm{ff},v}$ denote the number of layers, hidden
dimension, and FFN dimension of the ViT. Its standard multi-head-attention
projections cost $8s^2N_id_v^2$ FLOPs per image, while its two-projection
FFN costs $4s^2N_id_vd_{\mathrm{ff},v}$ FLOPs per image. We therefore define

\begin{equation}
\alpha_v=8+4\frac{d_{\mathrm{ff},v}}{d_v}.
\label{eq:alpha-v}
\end{equation}

For a ViT with independent per-image self-attention, its
quadratic attention cost must therefore be accumulated over images rather
than computed from one concatenated sequence. The ViT forward FLOPs are

\begin{equation}
\begin{aligned}
 C_v
\approx {}& L_v\left[
\alpha_vs^2Nd_v^2
+4s^4d_v\sum_{i=1}^{M}N_i^2
\right] \\
&+F_{\mathrm{patch}}+F_{\mathrm{proj}},
\end{aligned}
\label{eq:vit-flops}
\end{equation}

where $F_{\mathrm{patch}}$ and $F_{\mathrm{proj}}$ denote patch embedding and
projection into the LLM hidden space. The linear projection/FFN term depends
on the total visual-token count $N$, whereas the attention term depends on
the per-image distribution through $\sum_iN_i^2$. If all images contribute
equally, $N_i=N/M$, then

\begin{equation}
C_v
\approx L_v\left[
\alpha_vs^2Nd_v^2+\frac{4s^4N^2d_v}{M}
\right]+F_{\mathrm{patch}}+F_{\mathrm{proj}}.
\label{eq:vit-flops-equal-images}
\end{equation}

Thus, even at a fixed total number of visual tokens, distributing tokens
across more independently attended images reduces the quadratic component.

\paragraph{LLM forward computation.}
Let $T$ denote the number of text tokens and $S=N+T$ the LLM sequence length.
Let $L_l$, $d_l$, and $d_{\mathrm{ff},l}$ denote the LLM layer count,
hidden dimension, and FFN dimension. For grouped-query attention, $d_a$ and
$d_{kv}$ are the total query and KV widths, respectively. The attention
projections and gated FFN cost $2Sd_l(2d_a+2d_{kv})$ and
$6Sd_ld_{\mathrm{ff},l}$ FLOPs per layer. Causal attention contributes
approximately $2S^2d_a$ FLOPs. Thus,
\begin{equation}
\begin{aligned}
C_l\approx L_l\big[&2Sd_l(2d_a+2d_{kv})\\
&+6Sd_ld_{\mathrm{ff},l}+2S^2d_a\big]
+F_{\mathrm{embed/head}}.
\end{aligned}
\label{eq:llm-flops}
\end{equation}
The same full-attention expression is applied to every backbone layer in
this reference model; no model-specific gate correction is included.

Combining Eqs.~\ref{eq:vit-flops} and~\ref{eq:llm-flops}, the single-execution
ViT-to-LLM forward-compute ratio is

\begin{equation}
R=\frac{C_v}{C_l},\qquad
P_v=\frac{C_v}{C_v+C_l}=\frac{R}{1+R}.
\label{eq:vit-llm-forward-ratio}
\end{equation}

Here, $R$ is the ViT-to-LLM FLOP ratio and $P_v$ is the ViT fraction of the
combined forward pass. Both depend on the architecture, total visual-token
count, image partition, and text length.

\paragraph{Representative numerical estimates.}
Table~\ref{tab:ratio-16image}(a) lists the model parameters used in the
calculation. Under the quadratic-attention approximation, we use $M=16$
equally sized images, $T=100$ text tokens, and merge size $s=2$.
Table~\ref{tab:ratio-16image}(b) reports the resulting forward FLOP ratios,
with $N$ measured after spatial merging. For these numerical estimates,
we retain the Transformer-block terms and omit patch embedding, visual
projection, and LLM embedding/head costs in both numerator and denominator.

\begin{table*}[t]
\centering
\caption{Parameters and forward-compute ratios under the simplified full-attention model.
The estimates use 16 equally sized images, 100 text tokens, and spatial merge size 2.}
\label{tab:ratio-16image}
\begin{minipage}[t]{0.55\textwidth}
\centering
\small
\setlength{\tabcolsep}{2.5pt}
\textbf{(a) Model parameters}\\[3pt]
\begin{tabular}{lrrrrrrrr}
\toprule
Model & $L_v$ & $d_v$ & $d_{\mathrm{ff},v}$ & $L_l$ & $d_l$ & $d_{\mathrm{ff},l}$ & $d_a$ & $d_{kv}$ \\
\midrule
Qwen3.5-0.8B & 12 & 768 & 3072 & 24 & 1024 & 3584 & 2048 & 512 \\
Qwen3.5-2B & 24 & 1024 & 4096 & 24 & 2048 & 6144 & 2048 & 512 \\
Qwen3-VL-4B & 24 & 1024 & 4096 & 36 & 2560 & 9728 & 4096 & 1024 \\
Qwen3-VL-8B & 27 & 1152 & 4304 & 36 & 4096 & 12288 & 4096 & 1024 \\
\bottomrule
\end{tabular}

\end{minipage}\hfill
\begin{minipage}[t]{0.435\textwidth}
\centering
\small
\setlength{\tabcolsep}{3.5pt}
\textbf{(b) Forward FLOP ratio $R=C_v/C_l$}\\[3pt]
\begin{tabular}{lrrrr}
\toprule
Model & $N=3$K & $N=6$K & $N=9$K & $N=12$K \\
\midrule
Qwen3.5-0.8B & 0.705 & 0.642 & 0.597 & 0.565 \\
Qwen3.5-2B & 1.001 & 1.014 & 1.017 & 1.017 \\
Qwen3-VL-4B & 0.321 & 0.326 & 0.328 & 0.329 \\
Qwen3-VL-8B & 0.239 & 0.253 & 0.263 & 0.272 \\
\bottomrule
\end{tabular}
\end{minipage}
\end{table*}

The corresponding $P_v$ values are 36--41\% for Qwen3.5-0.8B,
approximately 50\% for Qwen3.5-2B, 24--25\% for Qwen3-VL-4B, and 19--21\% for
Qwen3-VL-8B over $N=3$K--12K. Thus, parameter count alone does not determine
the visual-compute share; attention width and image partition are also
material. These are single-forward computation ratios, not end-to-end
speedups or measured execution-time fractions.

In particular, Qwen3.5 uses a hybrid attention architecture. Its rows in
Table~\ref{tab:ratio-16image} describe the full-attention reference model,
not its actual layer mix. Exact architecture-level estimates would require
separate costs for linear- and full-attention layers. FLOP fractions are
also distinct from execution-time fractions: kernel efficiency, memory
traffic, and execution strategy affect the realized cost. The timing-difference estimates in
\S~\ref{sec:motivation} characterize execution time separately.

\subsection{Idealized Reuse Benefit}
\label{app:reuse-bound}
Consider an additive execution model, holding non-encoder costs fixed and
excluding changes in overlap. Let $T_{\mathrm{base}}$ be the baseline time
and $\Delta T_v$ the encoder work that can be removed while preserving
parameter-version and training semantics. Define
\begin{equation}
R_{\mathrm{reuse}}=\frac{\Delta T_v}{T_{\mathrm{base}}}.
\label{eq:reuse-ratio}
\end{equation}
If $T_{\mathrm{extra}}$ is the additional feature-management, gradient-routing,
and recomputation cost, the modeled reuse time is
\begin{equation}
T_{\mathrm{reuse}}=T_{\mathrm{base}}-\Delta T_v+T_{\mathrm{extra}}.
\label{eq:reuse-opt}
\end{equation}
Ignoring that additional cost gives the idealized speedup
\begin{equation}
S_{\mathrm{reuse}}^{\mathrm{ideal}}=
\frac{1}{1-R_{\mathrm{reuse}}}.
\label{eq:reuse-ratio-bound}
\end{equation}
This is an upper bound within the stated additive model, rather than a bound
on a system that also changes overlap or resource contention. Encoder time
fraction alone does not determine $R_{\mathrm{reuse}}$: required executions
remain, and incompatible parameter versions or forward states cannot be shared.

\subsection{Factors Governing Realized Gains}
\label{app:reuse-overhead}
\paragraph{Model and representation costs.}
A larger removable encoder fraction provides more potential savings, but
feature exchange can offset them. As shown in \S~\ref{sec:eval-vit}, the 4B
model has a smaller relative encoder cost and approximately five times the
2B feature and feature-gradient volumes at 9K visual tokens. The resulting
reuse-only speedups therefore differ substantially even though both models
eliminate repeated visual encoding.

\paragraph{Response multiplicity and parameter versions.}
Responses from the same prompt can share compatible encoder results. At a
fixed total response count $B$ and $n$ responses per prompt, there are $B/n$
unique visual inputs. Smaller $n$ increases the number of inputs that must be
encoded, processed, and transferred. Parameter updates further partition
consumers into groups that can share a forward execution; reuse does not
cross incompatible encoder versions.

\paragraph{Forward-state memory and recomputation.}
Retention avoids another encoder forward but keeps activations live until
backward. On-demand recomputation releases these states and performs one
additional forward per unique prompt (\S~\ref{sec:activation-management}).
Its cost therefore grows with the number of distinct prompts, as measured in
\S~\ref{sec:eval-vit}. Shared-feature memory also depends on representation
width and auxiliary outputs such as DeepStack features, rather than encoder
parameter count alone.

\paragraph{Interaction with I/O overlap.}
Removing encoder computation does not remove input processing, feature
exchange, or the separate encoder update. Without sufficient overlap, these
costs can offset much of the compute saving, as the $n=1$ experiment shows.
The cross-stage orchestration evaluated in \S~\ref{sec:eval-overlap}
addresses this remaining execution cost.

%% file: chapter/appendix/01_rl_workflow_and_modes.tex
\section{Encoder Reuse under Different Update Schedules}
\label{app:rl-workflow}
This section details the update schedules evaluated in
\S~\ref{sec:eval-correctness}. A mode $a/b$ denotes $a$ LLM optimizer updates
and $b$ ViT optimizer updates per RL iteration. These counts refer to parameter
updates, not micro-batches or backward invocations.

\paragraph{Version reuse and gradient collection.}
Table~\ref{tab:encoder-update-schedules} summarizes how each mode organizes
encoder reuse during actor update. In mode 1/1, the LLM and ViT each update
once. In mode 4/4, each LLM update is paired with a ViT update; the next update
therefore requires features from the new encoder version. In mode 4/1,
the encoder remains unchanged across four LLM updates, allowing those updates
to share compatible visual features. Their feature gradients are collected
for one encoder backward and optimizer update after the four LLM updates.

\begin{table}[!ht]
\centering
\caption{Encoder reuse and feature-gradient collection during actor update.
Modes give LLM/ViT optimizer updates per iteration.}
\label{tab:encoder-update-schedules}
\small
\setlength{\tabcolsep}{3pt}
\renewcommand{\arraystretch}{1.12}
\begin{tabular}{@{}lp{0.40\columnwidth}p{0.43\columnwidth}@{}}
\toprule
Mode & Encoder-version reuse & Gradient collection boundary \\
\midrule
1/1 & One version for the single LLM update & After the single LLM update \\
4/4 & A new version for each successive LLM update & After each LLM update \\
4/1 & One version across all four LLM updates & After all four LLM updates \\
\bottomrule
\end{tabular}
\end{table}

\paragraph{Relation to cross-stage reuse.}
Before the first ViT update, rollout, old-log-probability computation, and
the first actor update can share features when they require the same encoder
version and forward settings (\S~\ref{sec:reuse-semantics}). Mode 4/1 extends
this reuse interval across the remaining LLM updates; mode 4/4 instead ends
it at each ViT update. These intervals concern logical feature reuse:
on-demand recomputation may still repeat a forward pass to recover backward
state without changing its parameter version.

Mode 4/1 prescribes a different encoder update frequency from mode 4/4;
it does not replace four encoder optimizer steps with one equivalent step.
The aggregation proof in Appendix~\ref{app:gradient-proof} applies to the
contributions within each prescribed encoder update, with their original
loss weights and normalization preserved.

%% file: chapter/appendix/02_motivation_characterization.tex

%% file: chapter/appendix/03_gradient_aggregation_proof.tex
\section{Encoder-Gradient Aggregation Equivalence}
\label{app:gradient-proof}
\label{app:gradient-aggregation-proof}

\subsection{Shared Forward State and Loss Contributions}
For prompt $p$ and encoder parameter version $t$, let
$h_{p,t}=f_{\theta_t}(I_p;\xi_{p,t})$, where $\xi_{p,t}$ denotes forward
execution state, including stochastic choices that affect the result or its
derivative. Suppose $K$ downstream training contributions share this encoder
computation. Their total loss and feature gradients are
\begin{equation}
\mathcal L_p=\sum_{k=1}^{K}\mathcal L_p^{(k)}(h_{p,t}),\qquad
g_{p,t}^{(k)}=\nabla_{h_{p,t}}\mathcal L_p^{(k)}.
\end{equation}
Each loss contribution includes the weights, masks, and normalization
prescribed by the original training workflow. Aggregation sums these feature
gradients without introducing an additional averaging factor.

\subsection{Equivalence of Encoder Backward Execution}
Let $J_{p,t}=\partial f_{\theta_t}(I_p;\xi_{p,t})/\partial\theta_t$.
Independently backpropagating each contribution and accumulating the parameter
gradients gives $G_{p,t}^{\mathrm{separate}}=\sum_k
J_{p,t}^{\mathsf T}g_{p,t}^{(k)}$. Reverse-mode differentiation applies a
vector--Jacobian product, which is linear in the incoming feature
gradient~\cite{baydin2018automatic}. Hence,
\begin{align}
G_{p,t}^{\mathrm{separate}}
&=J_{p,t}^{\mathsf T}\left(\sum_{k=1}^{K}g_{p,t}^{(k)}\right)\\
&=J_{p,t}^{\mathsf T}g_{p,t}
=G_{p,t}^{\mathrm{aggregated}},
\end{align}
where $g_{p,t}=\sum_k g_{p,t}^{(k)}$. One encoder backward with the summed
feature gradient produces the same mathematical parameter gradient as the
individual encoder backwards. Summing across prompts preserves this equality
for the complete encoder update.

\subsection{Conditions for Preserving the Update}
All contributions must use the same visual input, encoder parameter version,
and forward execution state. Retention reuses the original autograd graph;
recomputation must reproduce the corresponding state to recover the same
Jacobian. Contributions must belong to the same prescribed encoder update;
they cannot be combined across parameter updates.

Loss scaling and normalization must remain unchanged. Gradient clipping and
other nonlinear transformations must occur at the same point as in the
original update. With the same accumulated gradient, optimizer state, and
update rule, the encoder receives the same mathematical parameter update.
Floating-point summation order can still introduce numerical differences.
Forward-only consumers do not contribute feature gradients.

%% file: chapter/appendix/04_scheduling_algorithms.tex
\section{Scheduling Algorithms and Execution Logic}
\label{app:scheduling-solvers}
The planner uses two levels of search. Algorithm~\ref{alg:profiling-scheduling}
enumerates chunk configurations and constructs a task graph for each one.
For a fixed graph, it invokes a scheduling solver: Greedy
(Algorithm~\ref{alg:greedy-scheduling}), CP-SAT
(Algorithm~\ref{alg:cpsat-scheduling}), or DP
(Algorithm~\ref{alg:dp-scheduling}). These are alternative implementations of
the solver $\mathcal A$ in Algorithm~\ref{alg:profiling-scheduling}, rather
than successive steps. Each returns a modeled schedule or failure; the outer
search compares feasible schedules across configurations. The pseudocode
abstracts implementation-specific data structures and constraint encodings.

\subsection{Common Configuration Search}
\label{app:schedule-algorithm}
Graph expansion assigns dependencies, resources, profiled durations, and memory
requirements to the tasks. The outer search retains the feasible schedule
with the lowest predicted makespan (\S~\ref{sec:profiling_scheduling}).

\begin{algorithm}[t]
\caption{Profile-Guided Schedule Selection}
\label{alg:profiling-scheduling}
\small
\begin{algorithmic}[1]
\Require Logical graph $G_L$, mapping $\rho$, profiles $\mathcal P$,
configurations $\mathcal K$, solver $\mathcal A$
\State $S^*\gets\bot$; $\widehat T^*\gets\infty$
\For{$\mathbf k\in\mathcal K$}
  \State $G_T\gets\textsc{ExpandAndAnnotate}(G_L,\mathbf k,\rho,\mathcal P)$
  \State $S\gets\mathcal A(G_T)$ \Comment{Choose a solver from Algorithms~\ref{alg:greedy-scheduling}--\ref{alg:dp-scheduling}}
  \If{$S$ is feasible and $\max_i e_i<\widehat T^*$}
    \State $(S^*,\widehat T^*)\gets(S,\max_i e_i)$
  \EndIf
\EndFor
\If{$S^*=\bot$} \State \Return failure \EndIf
\State \Return $(S^*,\textsc{ExtractComputeOrder}(S^*))$
\end{algorithmic}
\end{algorithm}

\subsection{Greedy Scheduling}
Greedy uses an as-soon-as-possible list-scheduling policy. At each simulated
time, it scans dependency-ready tasks in increasing task-ID order. These IDs
are assigned sequentially during graph construction and provide a deterministic
order. It starts a task immediately if its assigned resource is free and its
configured memory allocation fits; otherwise, it skips that task and continues
the scan. Tasks on different resources can therefore start at the same time.
When ready tasks compete for one resource, the first feasible task in task-ID
order starts. The policy does not rank tasks by duration or predicted overlap
benefit.

After the scan, Greedy advances to the earliest running-task completion,
processes all completions at that time, releases their execution resources,
and updates successor dependencies. Allocated memory remains live until its
designated release tasks complete, which can be later than the allocating
task's completion. If tasks remain unscheduled but no running task can enable
progress, the procedure reports failure. It makes each dispatch choice without
backtracking, giving a low-overhead feasible-order heuristic rather than an
optimization over future schedules. The events in
Algorithm~\ref{alg:greedy-scheduling} are offline simulation events.

\begin{algorithm}[t]
\caption{Greedy ASAP List Scheduling}
\label{alg:greedy-scheduling}
\small
\begin{algorithmic}[1]
\Require Annotated task graph $G_T$, configured memory capacities
\State $t\gets0$; initialize ready set $R$ from zero-indegree tasks
\State Initialize empty schedule $S$, running set $U$, and resource state
\While{some tasks remain unscheduled}
  \For{$i\in R$ in increasing task-ID order}
    \If{resource $r_i$ is free and the allocation of $i$ fits}
      \State Record $(i,t,t+d_i)$ in $S$ and $U$
      \State Reserve $r_i$ and its allocation; remove $i$ from $R$
    \EndIf
  \EndFor
  \If{$U=\varnothing$} \State \Return failure \EndIf
  \State $t\gets\min_{i\in U} e_i$
  \For{each task $i\in U$ completing at $t$}
    \State Remove $i$ from $U$ and release its execution resource
    \State Update successor indegrees; add newly ready tasks to $R$
  \EndFor
  \State Release allocations whose designated release tasks have completed
\EndWhile
\State \Return $S$
\end{algorithmic}
\end{algorithm}

\subsection{CP-SAT Scheduling}
CP-SAT~\cite{perron2023cpsat} minimizes the latest task completion time under
dependency, resource, and memory constraints. Preparation and post-processing
use their assigned I/O resources independently of compute resources. Memory
constraints use configured allocation sizes and release-task links. Each
allocation occupies a memory interval from the allocating task's start until
all its designated release tasks finish; cumulative interval demand must fit
the resource capacity. Task durations are rounded up to integer time units
before optimization. Algorithm~\ref{alg:cpsat-scheduling} states the model abstractly;
it does not prescribe an integer encoding. A feasible solution need not be a
proven optimum if search terminates before optimality is established.

\begin{algorithm}[t]
\caption{CP-SAT Task-Graph Scheduling}
\label{alg:cpsat-scheduling}
\small
\begin{algorithmic}[1]
\Require Annotated graph $G_T$
\State Create nonnegative task-time variables $s_i,e_i$
\State Add $e_i=s_i+d_i$ for each task
\State Add $s_j\ge e_i$ for each dependency $(i,j)$
\State Forbid overlapping intervals on each exclusive resource
\State Define allocation intervals ending at their latest release-task completion
\State Constrain cumulative allocation demand by each resource's capacity
\State Minimize $C_{\max}$ with $C_{\max}\ge e_i$ for every task
\State Solve the model
\If{a feasible solution is available}
  \State \Return its task schedule
\Else
  \State \Return failure
\EndIf
\end{algorithmic}
\end{algorithm}

\subsection{Dynamic Programming}
DP searches for the compute-task order that minimizes iteration makespan
on one exclusive compute domain. It does not enumerate I/O-task orders.
Instead, preparation, post-processing, and synchronization tasks follow a
fixed policy: start dependency-ready tasks as soon as their resources permit,
using increasing task-ID order when tasks compete for the same resource.
For each candidate compute order, this policy determines how the remaining
tasks progress and overlap with computation.

\paragraph{State and choices.}
A state $H$ records the current simulated time, completed tasks, running tasks
and their completion times, resource availability, and live memory allocations.
Let $C$ be the compute-task set and $\mathrm{Done}(H)$ the completed-task set.
The candidates for the next compute task are
\begin{equation*}
\mathcal A(H)=\{i\in C\setminus\mathrm{Done}(H):
\mathrm{Anc}_C(i)\subseteq\mathrm{Done}(H)\},
\end{equation*}
where $\mathrm{Anc}_C(i)$ contains the compute predecessors reachable along
dependency paths to $i$. A candidate's input preparation may still be pending;
being a candidate means that it can be chosen next, not that it can start
immediately.

\paragraph{State transition.}
For each candidate $i$, \textsc{Advance} simulates the fixed non-compute
policy until $i$ can start, then executes $i$ while other resources continue
to advance under that policy. It returns the state $H_i'$ at $i$'s completion,
or $\bot$ if dependencies, resources, or memory constraints prevent progress.
The search then chooses the next compute task from $H_i'$. Once all compute
tasks finish, \textsc{Drain} completes the remaining non-compute tasks.
Thus, choosing a different compute task can change both the waiting time
before computation and the I/O that overlaps with it.

\paragraph{Search objective.}
If $F(H)$ denotes the minimum remaining execution time from $H$, the recurrence is
\begin{equation*}
F(H)=\min_{i\in\mathcal A(H):\,H_i'\ne\bot}
\left[\mathrm{time}(H_i')-\mathrm{time}(H)+F(H_i')\right].
\end{equation*}
When all compute tasks are complete, $F(H)$ is the remaining non-compute
tail time; a state with no feasible completion has value $+\infty$.
Algorithm~\ref{alg:dp-scheduling} shows the core search: try each next compute
task, simulate its effect, and retain the order with the earliest final
completion. Here, $\pi$ is the partial compute-task sequence leading to $H$,
not the RL policy; $\pi\mathbin{\|}i$ appends task $i$ to this sequence.
$T^*$ and $\pi^*$ store the best complete makespan and compute order found
so far. \textsc{Search} updates these shared variables at completed schedules;
it does not return an exact value of $F(H)$ at each recursive call.
Search accelerations are omitted from the pseudocode for clarity.

\paragraph{Algorithm steps.}
Lines 3--9 handle a completed compute order: finish the remaining non-compute
tasks, update $(T^*,\pi^*)$ if the resulting makespan is smaller, and return.
Lines 10--15 explore the next compute choice: simulate each candidate $i$ and
recursively search from its resulting state if feasible.
Lines 17--21 start the search with an empty order and reconstruct the full
schedule from the best order found; $\bot$ denotes an unavailable or invalid result.

\begin{algorithm}[t]
\caption{DP Search over Compute-Task Orders}
\label{alg:dp-scheduling}
\small
\begin{algorithmic}[1]
\Require Initial state $H_0$, compute tasks $C$, fixed non-compute policy
\State $T^*\gets\infty$; $\pi^*\gets\bot$
\Function{Search}{$H,\pi$}
  \If{$C\subseteq\mathrm{Done}(H)$}
    \State $H_f\gets\Call{Drain}{H}$
    \If{$H_f\ne\bot$ and $\mathrm{time}(H_f)<T^*$}
      \State $(T^*,\pi^*)\gets(\mathrm{time}(H_f),\pi)$
    \EndIf
    \State \Return
  \EndIf
  \For{$i\in\mathcal A(H)$}
    \State $H_i'\gets\Call{Advance}{H,i}$
    \If{$H_i'\ne\bot$}
      \State \Call{Search}{$H_i',\pi\mathbin{\|}i$}
    \EndIf
  \EndFor
\EndFunction
\State \Call{Search}{$H_0,()$}
\If{$\pi^*=\bot$} \State \Return failure \EndIf
\State \Return $\Call{ReplayAndDrain}{H_0,\pi^*}$
\end{algorithmic}
\end{algorithm}

\paragraph{Implementation and scope.}
The implementation caches visited states and maintains the best complete
schedule found so far. It initializes this schedule by replaying Greedy's
compute order under the fixed non-compute policy, when feasible. A lower bound
from dependency paths and remaining resource workloads prunes states that
cannot improve the current best schedule. These mechanisms accelerate the
search without requiring an exact cached value of $F(H)$ for every state.
Equivalent chunks can also share state representations when their memory
release links permit it, and a waiting-first choice can be skipped when another
compute task fits entirely within its wait without delaying it or its
downstream non-compute tasks.

Optimality is relative to the fixed non-compute policy and requires completion
of the search. On timeout, the implementation can return the best feasible
schedule found without proving optimality; a state-limit error does not
establish infeasibility. Greedy and CP-SAT also support graphs with multiple
compute domains.

\subsection{From the Offline Schedule to Runtime Execution}
The selected chunk configuration determines runtime task granularity. Modeled
compute start times determine per-resource priorities $\pi_C^*$. At runtime,
events and dependencies advance tasks; each available compute resource executes
its highest-priority ready task. An unready higher-priority task does not block
a ready one. Execution need not reproduce the modeled start times or exact
order. Memory checks are confined to offline planning; runtime uses the
configured retention or recomputation strategy.

%% file: chapter/appendix/05_additional_experiments.tex
\section{Additional End-to-End and Workload-Sensitivity Results}
\label{app:supplementary}
\label{app:additional}
This section extends the model and input coverage of the main evaluation;
it does not introduce additional runtime mechanisms.

\subsection{Additional End-to-End Results}
\label{app:e2e-additional}

\begin{figure*}[t]
\centering
\includegraphics[width=0.98\textwidth]{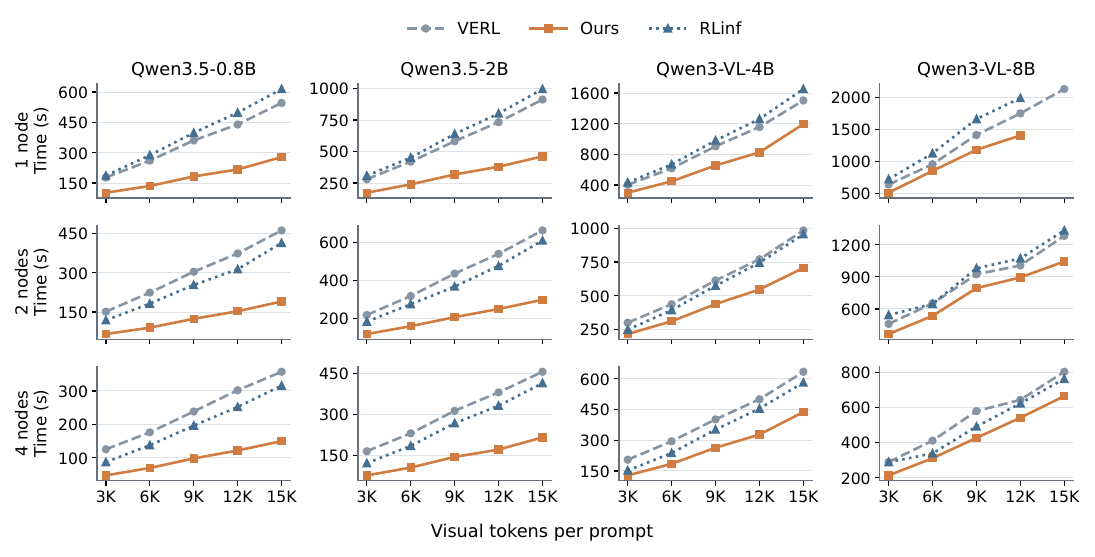}
\caption{Dense-model iteration times. Rows correspond to one,
two, and four nodes, and columns to the 0.8B, 2B, 4B, and 8B model
configurations. Missing points indicate runs without a stable timing
measurement.}
\label{fig:e2e-full-grid}
\end{figure*}

Figure~\ref{fig:e2e-full-grid} complements the two-node dense-model comparison in
\S~\ref{sec:eval-e2e} with additional cluster sizes and input lengths.
StageFlow has the lowest iteration time in every plotted configuration.
The comparison spans all four dense-model scales rather than only the
2B and 4B models used in the mechanism analyses.

\paragraph{Image count.}
We vary images per prompt at fixed total visual-token targets of 3K and 9K
to examine input composition beyond sequence length.

\begin{figure}[!htb]
\centering
\includegraphics[width=\columnwidth]{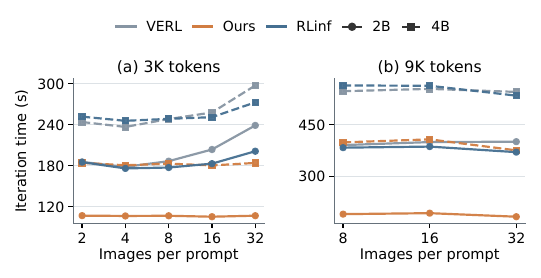}
\caption{Image-count sensitivity on two nodes at fixed total visual-token
targets of (a) 3K and (b) 9K.
Solid and dashed lines denote the 2B and 4B models, respectively.}
\label{fig:e2e-workload-sensitivity}
\end{figure}

Figure~\ref{fig:e2e-workload-sensitivity} complements the reuse analysis in \S~\ref{sec:eval-vit}.
StageFlow remains faster than both baselines across the plotted image counts. The image-count sweeps additionally show that
workloads with the same visual-token target can have different iteration times.
Changing image count can affect preprocessing, raw-data volume, and ViT token
composition even when the LLM input-length target remains fixed.